\documentclass[pre,twocolumn,superscriptaddress,showpacs,amsmath,amssymb,nofootinbib]{revtex4-2}

\usepackage[T1]{fontenc}
\usepackage{graphicx}
\usepackage{bm}
\usepackage{amsthm}
\usepackage{xcolor}
\usepackage[colorlinks=true,linkcolor=blue,citecolor=blue,urlcolor=blue]{hyperref}

\newcommand{\Z}{\mathbb{Z}}
\newcommand{\N}{\mathbb{N}}
\newcommand{\dsum}{s_n}
\newcommand{\Pro}{\mathrm{P}}
\newcommand{\cyc}{\mathrm{C}}
\newcommand{\rot}{\mathrm{R}}
\newcommand{\snk}{\mathrm{S}}
\newcommand{\Spread}{\Delta}

\newtheorem{theorem}{Theorem}
\newtheorem{proposition}[theorem]{Proposition}
\newtheorem{lemma}[theorem]{Lemma}
\newtheorem{corollary}[theorem]{Corollary}
\newtheorem{conjecture}[theorem]{Conjecture}
\theoremstyle{definition}

\theoremstyle{remark}
\newtheorem{remark}{Remark}

\begin{document}

\title{Fair turn orders for $N$ players: the Prouhet--Thue--Morse sequence,\\
boundary terms, and when to adapt}

\author{I. J. L. Diaz}
\email[Contact author: ]{ian.diaz@aqtech.com}
\affiliation{AQTech Power Prognostics, Florian\'{o}polis, SC, Brazil}

\date{December 20, 2026}

\begin{abstract}
When several players take turns choosing items of decreasing value, the order
of the turns decides how unfair the outcome is. For two players the
Thue--Morse order ABBABAAB\ldots\ is known to remove the first-mover advantage
to high order; for $N$ players its generalization is Prouhet's sequence (1851),
in which pick $k$ goes to player $\dsum(k)\bmod N$, with $\dsum$ the base-$N$ digit
sum. We ask when, why and by how much this order helps, for any game
length, three game models and value profiles of every shape. For fixed orders the unfairness
splits into bulk and boundary contributions. The Prouhet order cancels the bulk
at every order in $1/M$, so its worst case over stopping times is set by the end of the
game, $\Spread^\ast\sim M^{-(\ell+1)}$, with $\ell$ fixed by how flat the values are at
the end and by the base-$N$ digits of the number of picks $M$; the rotating and
snake orders keep a bulk term $M^{-2}$, and the fixed cycle $M^{-1}$. The Prouhet order
therefore wins by large factors when the values flatten at the end of the game
(but not at both ends) or the number of rounds is a multiple
of $N$, and is otherwise within a factor of 2.6 of the rotating and snake orders
for the model profiles tested; with positional advantage it wins by a full
power of the number of rounds when it is a multiple of $N$ or the
advantage fades by the end. For values singular at the first pick the exponent is
set by the singularity, and balanced orders differ only by a constant. There an
adaptive rule, in which the
players who are behind pick first, reaches the end-of-game law (proved for two
players, conjectured for more), unless the values are scale-free or
heavy-tailed, where a bound set by the first round limits every round-based rule. The
cancellation is that of a multipole of infinite order; the same counting gives
the exponents of repeated and random orders.
When the values are random and bounded, the bias of the balanced orders falls below the
fluctuations after 16 to 64 rounds for three to seven players; for values that
scale with the game the two decay together, so the order matters at every
length. An exhaustive search of short games (7 to 24 rounds) shows that for an
unknown length the Prouhet
order is optimal or nearly so for two players and within a factor of 1.5 to 28
of the optimum for three to five, while an order tailored to a known length
can be fairer by orders of magnitude. In practice most of the gain comes from
leaving the fixed cycle and, when the gains are public, from letting those behind
pick first; among fixed orders the Prouhet order is the one to use,
except where the snake is better: for values symmetric about the middle of the game
and for long pools stopped early.
\end{abstract}

\maketitle

\section{Introduction}\label{sec:intro}

Taking turns is the simplest way to share: players of a board or card game
draft cards from a common pool, sports leagues draft players, children pick
teams, and penalty shootouts and tennis tie-breaks decide who goes first. Every
fixed order gives some players an advantage, and the order of the turns decides
how large it is.

For two players the question has a classical answer. The Thue--Morse sequence
ABBABAAB\ldots~\cite{thue1912gegenseitige,morse1921recurrent}, found earlier by
Prouhet~\cite{prouhet1851memoire} and ubiquitous in combinatorics~\cite{allouche1999ubiquitous},
balances the first-mover advantage far better than strict alternation. This
kind of alternation is discussed in fair division~\cite{brams1999winwin}.
Richman analysed it as the fairest way for two captains to choose sides and
to pour two cups of coffee from a carafe whose strength increases with
depth~\cite{richman2001recursive}, and Bolker et al.\ extended the coffee problem to
more cups~\cite{bolker2016prouhet}. In sports, evidence of a first-kicker advantage in
penalty shootouts~\cite{apesteguia2010psychological}, later disputed on a larger
sample~\cite{kocher2012psychological} and in the laboratory~\cite{feri2013psychological},
led to the proposal of the
Thue--Morse order for shootouts~\cite{palacioshuerta2012tournaments}, to tests of
the ABBA serve order of tennis tie-breaks~\cite{cohenzada2018testing}, to a
proof that no fixed order, the Thue--Morse order included, makes a sudden-death
shootout exactly fair~\cite{lambers2021mathematical}, and to dynamic orders that
depend on the course of the shootout, such as the catch-up rule, which depends on
the previous round~\cite{brams2018making}, and the behind-first rule, in which the
team behind in the score kicks first~\cite{anbarci2021designing,csato2022fairness}.
In a duel between two poor shooters, the greedy rule that lets the player less
likely to win shoot next produces the Thue--Morse order~\cite{cooper2013greedy}.

For $N$ players the natural candidate is again Prouhet's: pick $k$ goes to player
$\dsum(k)\bmod N$, with $\dsum$ the base-$N$ digit sum. Prouhet showed that this rule
splits $\{0,\dots,N^m-1\}$ into $N$ classes with equal sums of $k^j$ for every
$j<m$~\cite{prouhet1851memoire,wright1959prouhet}, which also solves the Prouhet--Tarry--Escott
problem~\cite{borwein1994prouhet,raghavendran2019prouhet}, and the generalized Thue--Morse words it defines
have been studied in combinatorics on words~\cite{allouche2000sums,seebold2003generalizations}.
Bolker, Offner, Richman and Zara extended the construction to Latin-square
substitutions and partitions of any regularity, motivated by pouring coffee
into $b$ cups~\cite{bolker2016prouhet}, and Dolgopolov used the Thue--Morse sequence
to relate problems of negotiation, fair division and tournament
sequencing; he noted that for more than two agents the three-letter
analogue~\cite{oeis2026sum} loses some of its properties~\cite{dolgopolov2016equitable}.
Sections~\ref{sec:theory} and~\ref{sec:results} say which survive. For three
players who shoot at a target in turn until one hits, with a vanishing chance of
hitting, the greedy rule of Cooper and Dutle gives a different sequence: it is
played in rounds, every other round reverses the previous one, and it becomes
periodic, as observed over its first 5000 terms~\cite{oeis2026fair,cooper2013greedy}.
The sequence is therefore not new, and none of what follows depends on claiming it.

In fair division, picking sequences allocate indivisible goods among agents
with individual valuations~\cite{kohler1971class,bouveret2011general}.
For two agents with Borda utilities and independent random preferences,
strict alternation maximizes the expected utilitarian
welfare~\cite{kalinowski2013social}, while the sequences that minimize the
expected difference of the two utilities, searched up to 18 items, are usually
not balanced alternation, the Thue--Morse order, although it is fairer than strict
alternation~\cite{keith2019fair};
the welfare of general sequences has been compared~\cite{aziz2016welfare}, and
recursively balanced sequences, in which every agent picks once per round, have
been compared through their egalitarian welfare and maximin-share
guarantees; the best maximin-share guarantee comes from letting the agent who
picks last in the first round pick first in every later
round~\cite{celine2026comparing}. Draft rules, in which the agents pick in a fixed
sequence, have been characterized by axioms~\cite{coreno2026axiomatic}, and when
the items do not divide evenly the block-snake draft, a snake in which the agents
who receive fewer items pick first in every round, is singled out by axioms of
compensation~\cite{chernulich2026picks}. These are worst-case guarantees for given
valuations, or averages over random independent preferences. Our question is
complementary and closer to physics: all players share one value profile, and we
ask how the unfairness of the class of recursively balanced orders scales with
the length of the game, at an arbitrary stopping time, and what sets the
exponent. With one value profile the unfairness we measure is the largest envy,
in units of a fair share, and it also bounds the shortfalls from proportionality
and from the maximin share (Sec.~\ref{sec:measures}); every such order is
envy-free up to one item, which only guarantees a spread of order $1/M$, and the
question is how much faster each order does.

The answer is that the unfairness splits into bulk and boundary contributions,
and that this split decides when the Prouhet order helps:
\begin{enumerate}
\item The Prouhet order cancels every bulk contribution, at every order of an
expansion in $1/M$ (Theorem~\ref{thm:remainder}). Its worst case over stopping
times is set by the end of the game,
$\Spread^\ast\sim M^{-(\ell^\ast+1)}$ (Corollary~\ref{cor:boundary}), with $\ell^\ast$ fixed by
how flat the values are at the end and by the base-$N$ digits of $M$. The
rotating and snake orders keep a bulk term $M^{-2}$ and the fixed cycle $M^{-1}$
(Sec.~\ref{sec:others}). In practice: use the Prouhet order with a number of rounds
that is a multiple of $N$ or $N^2$.
\item Profiles flat at both ends favour the snake. For profiles singular at the
first pick the exponent is set by the singularity: every balanced order, the
rotating, snake and Prouhet orders among them, only sets a constant
(Proposition~\ref{prop:lattice}), and the fixed cycle has the same exponent or a
worse one.
\item The behind-first rule, in its natural $N$-player form, forgets the start of
the game and reaches the end-of-game law
(Propositions~\ref{prop:lock} and~\ref{prop:pairs}, Theorem~\ref{thm:bf}; in general,
Conjecture~\ref{conj:bf}). It wins by
orders of magnitude where the values scale with the game, but for scale-free
and heavy-tailed values a round bound holds for every round-based order, adaptive
or not (Proposition~\ref{prop:round_bound}).
\item The cancellation is that of a multipole of infinite order. Repeated blocks
of multipole order $a$ give $M^{-a}$ and random ones $M^{-(a+1/2)}$, a structure
shared with random multipolar driving~\cite{zhao2021random}, and the
relevance of aperiodic modulations~\cite{luck1993classification,hermisson1997aperiodic}
(Sec.~\ref{sec:physics}).
\item The same framework covers per-round drafts, where only the counts of
positions matter and the Prouhet order is no better than the rotating one, and
positional advantage, where the boundary law holds at the level of rounds and
the Prouhet order wins by a full power of their number (Secs.~\ref{sec:draft}
and~\ref{sec:real}). A map of the best order for each kind of profile and number
of players summarizes the results (Fig.~\ref{fig:phase}).
\item With random values, the systematic spread follows the same laws, and its
ratio to the fluctuations decides whether the order matters. For bounded values
the bias of the balanced orders falls below the fluctuations after 16 to 64
rounds for $N=3$ to 7 (512 for $N=10$); for values that scale with the game the ratio tends to a constant, so the
order matters at every length. The behind-first rule corrects the fluctuations
too (Sec.~\ref{sec:random}).
\end{enumerate}
An exhaustive search over round-based orders (Sec.~\ref{sec:optimal}) puts these
results in proportion. For an unknown game length, in the games searched (up to
24, 16, 19 and 13 rounds for two to five players), the optimal round-based order is
at most a factor 1.55 fairer than the Prouhet order for two players and 1.5 to 28
for three to five; the largest factors are for values that flatten at the end.
There, for four players, the factor peaks at 10 and 11 rounds; for five the
search is too short to show a trend, and in neither case does it show that the
factor stays bounded. The
behind-first rule comes closest to the optimum. For a known length an order
tailored to it is fairer by orders of magnitude. For two players, known
results on Littlewood polynomials~\cite{boyd1997problem,berend2006littlewood},
which our search reproduces, show that the Thue--Morse order is not the shortest
order that is exactly fair for all polynomial values of a given degree.

Section~\ref{sec:models} defines the orders, the game models and the measures of
fairness. Section~\ref{sec:theory} derives the bulk and boundary terms, the
singular profiles, the behind-first rule and the multipole picture.
Section~\ref{sec:results} presents the numerical results, and
Sec.~\ref{sec:discussion} discusses their limits and what they mean for the
design of real games.

\section{Models and fairness measures}\label{sec:models}

\subsection{Turn orders}\label{sec:orders}
\begin{figure}[t]
  \centering
  \includegraphics[width=\columnwidth]{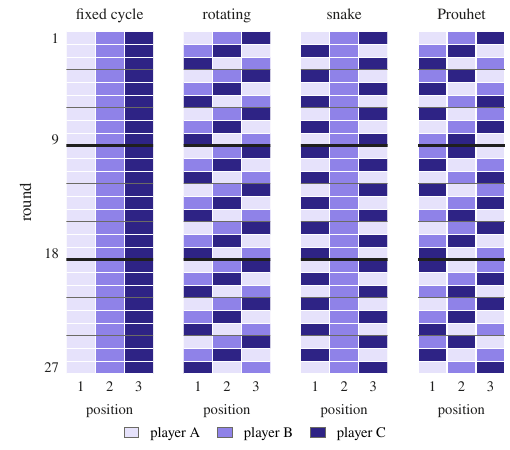}
  \caption{Turn orders for $n=3$: fixed cycle, rotating, snake and Prouhet
  (generalized Thue--Morse), first 81 picks. Each row is a round and each column a
  position in the round; the shade is the player who picks there. Thin and thick
  lines mark the blocks of $n$ and $n^2$ rounds.}
  \label{fig:sequences}
\end{figure}

There are $n$ players (the $N$ of the introduction), labelled $0,\dots,n-1$, and $M=nR$ picks grouped into $R$
rounds. A turn order is a map $\sigma:\{0,\dots,M-1\}\to\Z_n$. We consider
\begin{align}
\sigma_\cyc(k) &= k \bmod n, \\
\sigma_\rot(k) &= (k + \lfloor k/n\rfloor) \bmod n, \\
\sigma_\snk(k) &= \begin{cases} k\bmod n, & \lfloor k/n\rfloor \text{ even},\\
                   n-1-(k\bmod n), & \lfloor k/n\rfloor \text{ odd},\end{cases}\\
\sigma_\Pro(k) &= \dsum(k) \bmod n,
\end{align}
together with random permutations per round and numerically optimal sequences
(Sec.~\ref{sec:optimal}). Figure~\ref{fig:sequences} shows the first four for
$n=3$.

\begin{remark}[Practical rule]\label{rem:practical}
Every aligned block of $n$ picks of $\sigma_\Pro$ is a cyclic rotation:
$\sigma_\Pro(nr+j)=\sigma_\Pro(r)+j \bmod n$. Round $r$ is therefore started by
player $\dsum(r)\bmod n$, and play then proceeds cyclically.
\end{remark}

\subsection{Game models}\label{sec:games}
In all three models the players play $R$ rounds, one turn each per round, in
the order $\sigma$, and player $i$ collects a gain $G_i$; the order is the only
design choice. Items are valued the same way by every player, and players take
the most valuable item available when their turn comes (sincere, greedy
picking). With common values and an order fixed in advance this is a
subgame-perfect equilibrium (Proposition~\ref{prop:greedy}); strategic play with
player-specific valuations is studied in Sec.~\ref{sec:strategic}.

\paragraph{Game 1: common pool.} A pool of $M=nR$ items with values
$v_0\ge v_1\ge\dots\ge v_{M-1}>0$ is visible to all, so pick $k$ takes the item of
value $v_k$. The values follow a profile, $v_k=f(k/M)$ with $f$ positive and
decreasing on $[0,1]$, or are the order statistics of $M$ i.i.d.\ draws from a
distribution $F$: their expected values (Sec.~\ref{sec:heavy}) or one random
realization per game (Sec.~\ref{sec:random}). This is the setting of a card
draft from a common pool, of the professional football draft that Kohler and
Chandrasekaran took as their example~\cite{kohler1971class}, or of choosing
teams~\cite{richman2001recursive}.

\paragraph{Game 2: per-round draft.} Each round reveals $n$ fresh items, i.i.d.\
from $F$ and independent of the other rounds, and the players of the round take
them in the round's order. The player in position $p$ receives the $p$-th largest
of the $n$ draws (Sec.~\ref{sec:draft}). This is a booster draft, or any game in
which a new set of options appears every round.

\paragraph{Game 3: positional advantage.} There are no items: the player in
position $p$ of round $r$ receives $a(p,r)\ge0$, decreasing in $p$, the advantage of
moving earlier in the round. It may change during the game, as the first-move
advantage of a board game does between its opening and its end. We use the seat
model $a(p,r)=w_p\,g(r/R)$ (Sec.~\ref{sec:real}).

\subsection{Fairness measures}\label{sec:measures}
Cumulative gain $G_i(t)=\sum_{k<t,\ \sigma(k)=i} v_k$, total $T(t)=\sum_i G_i(t)$,
normalized gain $g_i(t)=G_i(t)/T(t)$,
\begin{align}
D(t) &= \frac1n\sum_{i}\Bigl|g_i(t)-\frac1n\Bigr|, \\
\Spread(t) &= \frac{\max_i G_i(t)-\min_i G_i(t)}{T(t)/n}.
\end{align}
Unless stated otherwise, a game of $M=nR$ picks shares a pool whose values are
$v_k=f(k/M)$, so that the whole pool is used whatever the length of the game
(``consumed'' convention), and we write $\Spread(M)$ for the spread at the end.
The worst case over game lengths is
\begin{equation}
\Spread^\ast(M)=\max_{M/2< M'\le M,\ n\mid M'}\Spread(M').
\end{equation}
With common values the spread measures envy. Player $i$ values the items of
player $j$ at $G_j$, so the envy of $i$ towards $j$ is $G_j-G_i$, and $\Spread$ is
the largest envy in units of the proportional share $T/n$. Every order in which
each player picks once per round is envy-free up to one item
here~\cite{amanatidis2026revisiting}: the item a player takes in round $r-1$ is
worth at least the one any other player takes in round $r$, so
$G_j-G_i\le v_0-v_{M-1}$ and
\begin{equation}\label{eq:ef1}
\Spread\le\frac{n\,(v_0-v_{M-1})}{T}.
\end{equation}
For values scaled with the game this guarantee is $O(M^{-1})$; the fixed cycle
comes within a factor $(n-1)/n$ of it [Eq.~\eqref{eq:cyclic}], and the round bound
of Proposition~\ref{prop:round_bound} is its counterpart from below.
Proportionality and the maximin share follow from $\Spread$ as well: the largest
shortfall from a proportional share, $(T/n-\min_iG_i)/(T/n)$, lies between
$\Spread/n$ and $(n-1)\Spread/n$, and since with common values the maximin share
of every player is at most $T/n$, every player receives at least a fraction
$1-(n-1)\Spread/n$ of it. The scaling laws below are therefore also laws for how
fast the envy and the shortfalls from proportionality and from the maximin share
vanish with the length of the game, which a guarantee such as
Eq.~\eqref{eq:ef1} does not give.

\begin{figure}[t]
  \centering
  \includegraphics[width=\columnwidth]{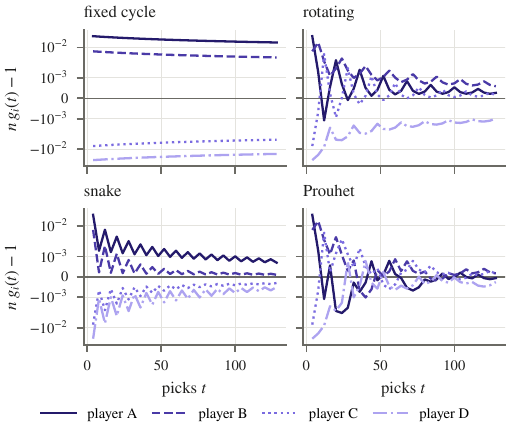}
  \caption{Relative excess share $n\,g_i(t)-1$ of each player at the end of every
  round, $n=4$, values $f(k/M)$ with $f(x)=1/(1+2x)$ and $M=128$, under the four
  fixed orders (symmetric logarithmic scale, linear within $10^{-3}$ of zero). The
  fixed cycle keeps its ordering; the rotating and snake orders keep a systematic
  leader or laggard, the bulk term; the Prouhet order does not.}
  \label{fig:trajectories}
\end{figure}

The alternative, a long pool $f(k/L)$ stopped after $t\ll L$ picks, is discussed
in Sec.~\ref{sec:fixedpool}. For random values we also report the probability
that each player ends with the largest gain. We write $\bar f=\int_0^1 f\,dx$, so that
$T(M)=M\bar f+O(1)$. Figure~\ref{fig:trajectories} shows the normalized gains
along one game for the four fixed orders.

\section{Bulk and boundary terms}\label{sec:theory}

Write $M=\sum_{L\ge0}d_L n^L$ in base $n$ ($d_0=0$, since $n\mid M$), let
$\nu=\nu_n(M)\ge1$ be the number of trailing zero digits, and let
$S_{\ell,i}(M)=\sum_{k<M,\ \sigma(k)=i}(M-k)^\ell$. Expanding the profile around
the \emph{end} of the game,
\begin{equation}\label{eq:taylor_end}
f\!\left(\tfrac{k}{M}\right)=\sum_{\ell\ge0}\frac{(-1)^\ell f^{(\ell)}(1)}{\ell!\,M^\ell}\,(M-k)^\ell ,
\end{equation}
the gains become $G_i=\sum_\ell (-1)^\ell f^{(\ell)}(1)\,S_{\ell,i}(M)/(\ell!\,M^\ell)$,
exactly when $f$ is a polynomial. Everything therefore rests on the integer
imbalances $I_\ell(M)=\max_i S_{\ell,i}(M)-\min_i S_{\ell,i}(M)$.

\subsection{The Prouhet order}\label{sec:prouhet}

\begin{lemma}[Self-similarity]\label{lem:self}
For $L\ge0$, $c\ge0$ and $0\le j<n^L$,
$\sigma_\Pro(c\,n^L+j)=\sigma_\Pro(c)+\sigma_\Pro(j) \bmod n$. Every aligned block of
$n^L$ picks is the first such block with its class labels cyclically shifted.
\end{lemma}
\begin{proof}
The base-$n$ digits of $c\,n^L+j$ are those of $j$ followed by those of $c$, so
the digit sums add.
\end{proof}

\begin{figure}[t]
  \centering
  \includegraphics[width=\columnwidth]{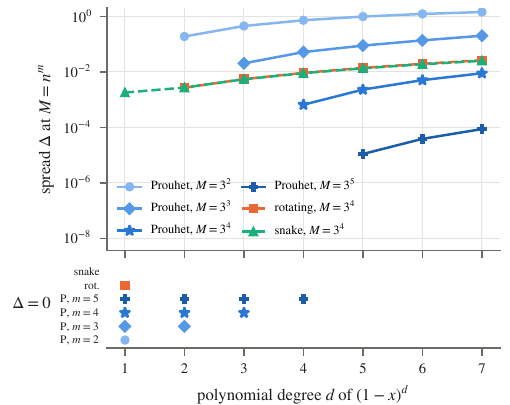}
  \caption{Exact spread at $M=n^m$ picks, $n=3$, for the values $(1-x)^d$, as a
  function of the degree $d$. The Prouhet order ($m=2$ to $5$, light to dark blue, one marker per $m$)
  is exactly fair for $d<m$ (Theorem~\ref{thm:exact}); exact zeros are shown in the
  band below the axis. The rotating and snake orders at $M=3^4$ are shown for
  comparison: only the rotating order is exact, and only for $d=1$.}
  \label{fig:ladder}
\end{figure}

\begin{theorem}[Exact cancellation]\label{thm:exact}
If $n^L\mid M$, then for every polynomial $g$ of degree $<L$ the class sums
$\sum_{k<M,\ \sigma_\Pro(k)=i}g(k)$ do not depend on $i$.
\end{theorem}
\begin{proof}
Split $[0,M)$ into aligned blocks of $n^L$ picks. On block $c$, $g(c\,n^L+j)$ is
a polynomial of degree $<L$ in $j$, and by Lemma~\ref{lem:self} the classes are
those of $[0,n^L)$ relabelled by a cyclic shift. Prouhet's theorem
\cite{prouhet1851memoire,wright1959prouhet} states that the classes of $[0,n^L)$ have equal
power sums up to degree $L-1$, so each block contributes equally to every class.
\end{proof}
Prouhet's original statement is the case $M=n^L$; the point here is that only
divisibility of $M$ matters. Figure~\ref{fig:ladder} shows the resulting ladder
for $n=3$: at $M=3^m$ the Prouhet order is exactly fair for every polynomial
profile of degree $d<m$.

\begin{theorem}[Low-digit dependence]\label{thm:digits}
$I_\ell(M)=I_\ell\bigl(M \bmod n^{\ell+1}\bigr)$, with $I_\ell(0)=0$. In particular
$I_\ell(M)=0$ for $\ell<\nu$, and $I_\ell(M)$ depends only on the digits
$d_\nu,\dots,d_\ell$; it is bounded uniformly in $M$.
\end{theorem}
\begin{proof}
Write $M=A\,n^{\ell+1}+B$ with $0\le B<n^{\ell+1}$. On $[0,A\,n^{\ell+1})$ the
weight $(M-k)^\ell$ is a polynomial of degree $\ell$ in $k$, so by
Theorem~\ref{thm:exact} this part contributes equally to all classes. On the
remainder, $k=A\,n^{\ell+1}+j$ with $j<B$, the weight is $(B-j)^\ell$ and, by
Lemma~\ref{lem:self}, the classes are those of $[0,B)$ shifted by
$\sigma_\Pro(A)$, which leaves the spread unchanged.
\end{proof}

\begin{proposition}[Leading boundary term]\label{prop:I1}
For $\nu=1$, $I_1(M)=q(n-q)$ with $q=d_1=(M/n)\bmod n$.
\end{proposition}
\begin{proof}
By Theorem~\ref{thm:digits}, $I_1(M)=I_1(nq)$. The first $q<n$ rounds start with
players $0,1,\dots,q-1$, so player $i$ sits in position $(i-r)\bmod n$ of round
$r$ and $S_{1,i}=\sum_{r<q}\bigl[n(q-r)-((i-r)\bmod n)\bigr]$. The position sum
$P_q(a)=\sum_{r<q}((a-r)\bmod n)$ is a sum of $q$ distinct positions, since
$q<n$, so it lies between the sums of the $q$ smallest and the $q$ largest positions,
$q(q-1)/2$ (attained at $a=q-1$) and $q(n-1)-q(q-1)/2$ (attained at $a=n-1$), a spread
of $q(n-q)$.
\end{proof}

Combining Eq.~\eqref{eq:taylor_end} with Theorem~\ref{thm:digits}: the sum over
the bulk of the game cancels identically, and only a bounded number of picks
near the end, fixed by the low digits of $M$, can contribute. For a smooth $f$
the expansion~\eqref{eq:taylor_end} need not converge, but the cancellation
survives to every order in $1/M$.

\begin{theorem}[No bulk term at any order]\label{thm:remainder}
Let $f\in C^{K+1}([0,1])$ for some $K\ge1$, let $n\mid M$ and $\nu=\nu_n(M)$.
Then, for the Prouhet order,
\begin{equation}\label{eq:all_orders}
G_i(M)=\gamma(M)+\sum_{\ell=\nu}^{K-1}\frac{(-1)^\ell f^{(\ell)}(1)}{\ell!\,M^\ell}\,
S_{\ell,i}(M)+E_i(M),
\end{equation}
where $\gamma(M)$ does not depend on $i$ (the sum is empty if $\nu\ge K$) and
\begin{equation}\label{eq:remainder}
\begin{split}
\max_{i,j}|E_i-E_j|&\le\frac{C_K}{M^K},\\
C_K&=n^{(K+1)^2}\Bigl[\frac{\|f^{(K)}\|_\infty}{(K+1)!}
+\frac{\|f^{(K+1)}\|_\infty}{(K+2)!}\Bigr].
\end{split}
\end{equation}
\end{theorem}
\begin{proof}
Let $N=n^{K+1}$ and $M=aN+B$ with $0\le B<N$. \emph{Bulk.} On the aligned block
$[cN,(c+1)N)$, $c<a$, expand $f((cN+j)/M)$ in $j$ to degree $K$ around $j=0$.
The Taylor polynomial has degree $K<K+1$ in $j$, so by Lemma~\ref{lem:self} and
Prouhet's theorem its class sums on the block do not depend on $i$. The
remainder obeys $|\rho|\le\|f^{(K+1)}\|_\infty(j/M)^{K+1}/(K+1)!$, and summing
over $j<N$ and over at most $M/N$ blocks gives
$\sum|\rho|\le\|f^{(K+1)}\|_\infty N^{K+1}/[(K+2)!\,M^K]$.
\emph{Tail.} On $[aN,M)$ use Eq.~\eqref{eq:taylor_end} to degree $K-1$, with
remainder $|\rho|\le\|f^{(K)}\|_\infty((M-k)/M)^K/K!$. Since $1\le M-k\le B<N$,
the sum of the remainders is at most $\|f^{(K)}\|_\infty N^{K+1}/[(K+1)!\,M^K]$.
The polynomial part gives, for each $\ell<K$, the class sums $T_{\ell,i}$ of
$(M-k)^\ell$ over the tail. On $[0,aN)$ the weight $(M-k)^\ell$ is a polynomial of
degree $\ell<K+1$ in $k$, and $n^{K+1}\mid aN$, so by Theorem~\ref{thm:exact}
$S_{\ell,i}(M)-T_{\ell,i}$ does not depend on $i$. For $\ell<\nu$, $S_{\ell,i}(M)$
does not depend on $i$ either (Theorem~\ref{thm:digits}). Let $E_i$ collect the
remainders of the picks of player $i$; then
$|E_i-E_j|\le\sum_k|\rho_k|\le C_K/M^K$.
\end{proof}

Up to $O(M^{-K})$, then, the gains differ only through the derivatives of $f$
at the end of the game and the integers $S_{\ell,i}(M)$, which depend only on
the low digits of $M$ (Theorem~\ref{thm:digits}). The interior of the profile
enters only through $C_K$. For a polynomial of degree $d$, $C_{d+1}=0$ and
Eq.~\eqref{eq:all_orders} is exact.

\begin{corollary}[Boundary law]\label{cor:boundary}
Let $\ell^\ast=\min\{\ell\ge\nu:\ f^{(\ell)}(1)\ne0\}$ and $f\in C^{\ell^\ast+2}([0,1])$
with $\bar f>0$. Then
$\bigl|\max_iG_i-\min_iG_i-|f^{(\ell^\ast)}(1)|\,I_{\ell^\ast}(M)/(\ell^\ast!\,M^{\ell^\ast})\bigr|
\le C_{\ell^\ast+1}/M^{\ell^\ast+1}$, and
\begin{equation}\label{eq:boundary_law}
\Spread_\Pro(M)=\frac{n}{\bar f}\,
\frac{|f^{(\ell^\ast)}(1)|}{\ell^\ast!}\,\frac{I_{\ell^\ast}(M)}{M^{\ell^\ast+1}}
+O\bigl(M^{-(\ell^\ast+2)}\bigr),
\end{equation}
with a constant that depends on $n$, $\ell^\ast$ and $f$ only.
\end{corollary}
\begin{proof}
Take $K=\ell^\ast+1$ in Theorem~\ref{thm:remainder}: the only surviving term of
the sum is $\ell=\ell^\ast$. Then use $|T(M)-M\bar f|\le\|f'\|_\infty/2$ and the
bound on $I_{\ell^\ast}(M)$ of Theorem~\ref{thm:digits}.
\end{proof}
In particular, for $\nu=1$, $f'(1)\ne0$ and $f\in C^3([0,1])$,
\begin{equation}\label{eq:prouhet_nu1}
\Spread_\Pro(M)=\frac{n\,q(n-q)\,|f'(1)|}{\bar f\,M^2}+O(M^{-3}).
\end{equation}

\begin{remark}[Size of the remainder]\label{rem:remainder}
The constant $C_K$ is far from sharp. For $e^{-x}$, $e^{-5x}$ and
$1-\sin(\pi x/2)$ (for which $f'(1)=0$, so $\ell^\ast=2$ even at $\nu=1$),
$n\in\{2,3,5,10\}$, $\nu\in\{1,2\}$ and $R\le1024$, the measured
$M^{\ell^\ast+1}$ times the error of the corollary levels off, which confirms its
order, and stays below $C_{\ell^\ast+1}$ by factors between $2\times10^2$ and
$6\times10^8$. For $1-\sin(\pi x/2)$ also
$f'''(1)=0$, and Theorem~\ref{thm:remainder} with $K=\ell^\ast+2$ predicts an
error $O(M^{-4})$; this is what is seen for $n\le5$.
The expansion is asymptotic, not convergent: $C_K$ grows like $n^{K^2}$, and $I_\ell(M)$ is bounded
only by $n^{(\ell+1)^2}/(\ell+1)$, so the $\ell$-th term is small only once $M$
is well beyond $n^{\ell+1}$. Together with the growth of $I_\ell$ with $n$
(Table~\ref{tab:Iell}) and of $|f^{(\ell)}(1)|$ with $\ell$ for fast-decaying
profiles, this sets a crossover length, roughly
$M^\ast\sim|f''(1)|I_2/(2|f'(1)|I_1)$ for $\nu=1$, below which the next order
dominates. It explains the slow convergence of $e^{-5x}$ at $n\ge7$
(Sec.~\ref{sec:others}). Finally, $C_K$ involves $\|f^{(K+1)}\|_\infty$ over the
whole interval: the theorem says nothing about profiles singular at $x=0$, and
that is where the boundary picture breaks down (Sec.~\ref{sec:heavy}).
\end{remark}

\begin{table}[t]
\caption{Largest integer imbalances $I_\ell$ over the relevant digits, for
$\nu=1$ ($I_1=\max_q q(n-q)$ and $I_2$ maximized over $d_1\ne0$, $d_2$) and for
$\nu=2$ ($I_2$ maximized over $d_2\ne0$). Computed exactly.}
\label{tab:Iell}
\begin{ruledtabular}
\begin{tabular}{rrrr}
$n$ & $I_1$ ($\nu=1$) & $I_2$ ($\nu=1$) & $I_2$ ($\nu=2$)\\
2 & 1 & 3 & 4\\
3 & 2 & 23 & 18\\
4 & 4 & 84 & 64\\
5 & 6 & 243 & 200\\
7 & 12 & 1240 & 1078\\
10 & 25 & 6960 & 6500
\end{tabular}
\end{ruledtabular}
\end{table}

\begin{figure*}[t]
  \centering
  \includegraphics[width=\textwidth]{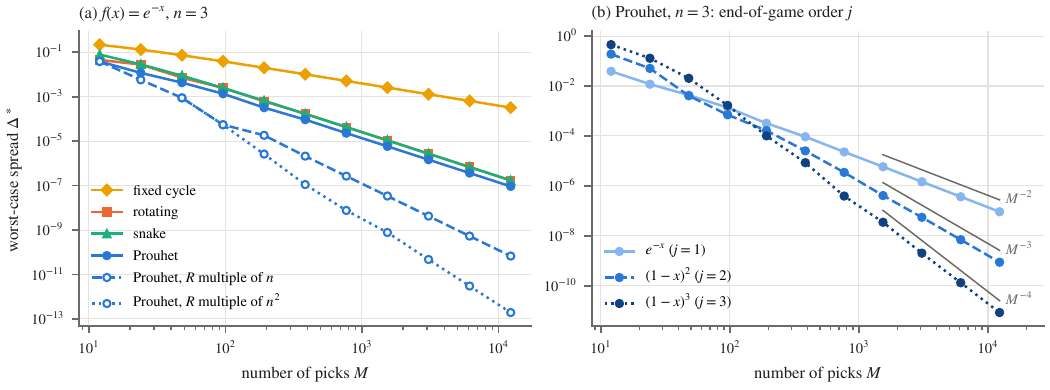}
  \caption{Worst-case spread $\Spread^\ast(M)$ over stopping times, in windows of
  game lengths $(M/2,M]$.
  (a) $f(x)=e^{-x}$, $n=3$: fixed cycle, rotating, snake and Prouhet orders
  (slopes $-1$, $-2$, $-2$, $-2$), and the Prouhet order with the number of rounds
  a multiple of $n$ and of $n^2$ (slopes $-3$, $-4$).
  (b) Prouhet order, $n=3$, profiles whose first non-vanishing derivative at the
  end of the game has order $j=1,2,3$; gray lines show the slopes $-(j+1)$ of the
  boundary law, Eq.~\eqref{eq:boundary_law}.}
  \label{fig:scaling}
\end{figure*}

\subsection{Rotating, snake and fixed orders}\label{sec:others}
For the other orders, expand each round around its own start,
$f((nr+p)/M)=f(x_r)+f'(x_r)\,p/M+O(M^{-2})$ with $x_r=nr/M$. The $f(x_r)$ terms
are shared equally. In the fixed cycle player $i$ always sits at $p=i$, so the
$f'$ terms add up coherently:
\begin{equation}\label{eq:cyclic}
\Spread_\cyc(M)=\frac{(n-1)\,|f(1)-f(0)|}{\bar f\,M}+O(M^{-2}).
\end{equation}
In the rotating order the positions repeat in every block of $n$ rounds. A
second expansion inside each block leaves a Riemann sum of $f''$, i.e.\ a
\emph{bulk} term proportional to $f'(1)-f'(0)$, plus the boundary term of the
last $q$ rounds:
\begin{equation}\label{eq:rotating}
\begin{split}
\Spread_\rot(M)={}&\frac{n}{\bar f M^2}\,\operatorname*{range}_i\Bigl[
\frac{f'(1)-f'(0)}{n}\,W(i)\\
&+f'(1)\,P_q(i)\Bigr]+O(M^{-3}),
\end{split}
\end{equation}
with $W(a)=\sum_{j<n}j\,((a-j)\bmod n)$. In the snake order consecutive rounds
reverse each other. With $u_i=i-(n-1)/2$, player $i$ sits at position
$(n-1)/2+(-1)^r u_i$ of round $r$. Expanding $f$ around the middle of each round,
the terms odd in $u_i$ alternate in sign from round to round, and their sum over
rounds reduces to the two ends of the game (Boole summation); the terms even in
$u_i$ are Riemann sums, i.e.\ bulk terms, and the one of order $u_i^m$ is
proportional to $f^{(m-1)}(1)-f^{(m-1)}(0)$ at leading order. To second order,
with $h=1/M$ and $s=-(-1)^R$,
\begin{equation}\label{eq:snake_gains}
\begin{split}
G_i={}&\gamma+h\Bigl[\frac{u_i}{2}\bigl(f'(0)+s f'(1)\bigr)
+\frac{u_i^2}{2n}\bigl(f'(1)-f'(0)\bigr)\Bigr]\\
&-h^2\Bigl[\frac{u_i}{4}\bigl(f''(0)+s f''(1)\bigr)
+\frac{u_i^2}{4n}\bigl(f''(1)-f''(0)\bigr)\Bigr]\\
&+O(h^3),
\end{split}
\end{equation}
with $\gamma$ the same for every player; the $h^2$ terms come from the
Euler-Maclaurin and Boole corrections at the two ends. For decreasing $f$ the
order-$h$ part is monotonic in $u_i$, so its range is attained at $i=0$ and
$i=n-1$, where $u_i^2$ is the same, and
\begin{equation}\label{eq:snake}
\Spread_\snk(M)=\frac{n(n-1)\,|f'(1)\mp f'(0)|}{2\,\bar f\,M^2}+O(M^{-3}),
\end{equation}
with the minus sign for an even number of rounds and the plus sign for an odd one.

\begin{proposition}[Leading terms of the other orders]\label{prop:others}
Let $f\in C^3([0,1])$ with $\bar f>0$. Then Eqs.~\eqref{eq:cyclic}
and~\eqref{eq:rotating} hold, and for decreasing $f$ so does Eq.~\eqref{eq:snake}.
\end{proposition}
\begin{proof}
Write $h=1/M$, $x_r=nr/M$, and let $p_r(i)$ be the position of player $i$ in round
$r$, so that $G_i=\sum_{r<R}f(x_r+p_r(i)h)$. Since $T=M\bar f+O(1)$, an error
$O(h^2)$ in the differences $G_i-G_j$ is an error $O(M^{-3})$ in $\Spread$.
\emph{Fixed cycle:} $p_r(i)=i$, so $G_i-G_0=ih\sum_rf'(x_r)+O(Rh^2)$, and the
Riemann sum $\sum_rf'(x_r)=(M/n)[f(1)-f(0)]+O(1)$ gives
$G_i-G_0=i[f(1)-f(0)]/n+O(h)$, hence Eq.~\eqref{eq:cyclic}.
\emph{Rotating:} $p_r(i)=(i-r)\bmod n$. Expanding to second order,
$G_i=\sum_rf(x_r)+h\sum_rf'(x_r)p_r(i)+\tfrac{h^2}{2}\sum_rf''(x_r)p_r(i)^2+O(Rh^3)$.
The first sum is common to all players. In the third, each player takes each
position once in every aligned block of $n$ rounds, so the block sums differ by
$O(h^3)$ between players, and the incomplete last block adds $O(h^2)$. Let
$R=Bn+q$ with $0\le q<n$. In block $b<B$, write $f'(x_{bn+j})=f'(y_b)+f''(y_b)\,jnh+O(h^2)$
with $y_b=x_{bn}$; since $\sum_jp_{bn+j}(i)=n(n-1)/2$ for every $i$ and
$\sum_j j\,p_{bn+j}(i)=W(i)$, the block contributes a common term plus
$f''(y_b)\,nh\,W(i)+O(h^2)$. The Riemann sum $\sum_{b<B}f''(y_b)=[f'(1)-f'(0)]/(n^2h)+O(1)$
turns these into $W(i)[f'(1)-f'(0)]/n+O(h)$. In the last $q$ rounds
$f'(x_r)=f'(1)+O(h)$ and $\sum_{j<q}p_{Bn+j}(i)=P_q(i)$, which gives the term
$f'(1)P_q(i)$. Collecting, $G_i=\gamma+h\{W(i)[f'(1)-f'(0)]/n+f'(1)P_q(i)\}+O(h^2)$
with $\gamma$ common, hence Eq.~\eqref{eq:rotating}.
\emph{Snake:} with $c=(n-1)/2$ and $y_r=x_r+ch$, player $i$ sits at $c+(-1)^ru_i$, so
$G_i=\sum_rf(y_r)+u_ih\sum_r(-1)^rf'(y_r)+\tfrac{u_i^2h^2}{2}\sum_rf''(y_r)+O(Rh^3)$.
For $\varphi\in C^2$, pairing consecutive terms gives
$\sum_{r<R}(-1)^r\varphi(r/R)=\tfrac12[\varphi(0)+s\,\varphi(1)]+O(1/R)$ with
$s=-(-1)^R$ (Boole summation at lowest order), and the Riemann sum gives
$\sum_rf''(y_r)=(M/n)[f'(1)-f'(0)]+O(1)$. Hence
$G_i=\gamma+h\{\tfrac{u_i}{2}[f'(0)+sf'(1)]+\tfrac{u_i^2}{2n}[f'(1)-f'(0)]\}+O(h^2)$, the
order-$h$ part of Eq.~\eqref{eq:snake_gains}. For decreasing $f$,
$|f'(0)+sf'(1)|\ge|f'(1)-f'(0)|\ge2c|f'(1)-f'(0)|/n$, so this quadratic in $u_i$ is
monotonic on $[-c,c]$; its range is $c\,|f'(0)+sf'(1)|\,h$, which is
Eq.~\eqref{eq:snake}.
\end{proof}
The $h^2$ terms of Eq.~\eqref{eq:snake_gains} follow in the same way from the next
terms of the Euler--Maclaurin and Boole formulas; we checked them numerically
(below).

Equations~\eqref{eq:prouhet_nu1}--\eqref{eq:snake} agree with the exact
computations for $n\le10$ and the profiles $1-x$, $e^{-x}$ and $e^{-5x}$: the
worst cases over $R\in(2048,4096]$ match to within $5\times10^{-4}$ for the
fixed, rotating and snake orders and to within $6\times10^{-3}$ for the Prouhet
order, except for the Prouhet order with $e^{-5x}$ at $n\ge7$, which is still
pre-asymptotic there (ratios 1.12 and 1.72 for $n=7,10$; see Table~\ref{tab:Iell}
for the origin of the slow convergence).
Figure~\ref{fig:scaling} shows the resulting scaling for
$n=3$. They imply:
\begin{enumerate}
\item The fixed cycle is $O(M^{-1})$, the other three orders are $O(M^{-2})$ for
generic profiles.
\item The Prouhet order has no bulk term: its leading coefficient involves only
$f'(1)$. When the values flatten out at the end of the game ($f'(1)=0$) it
gains a full order, $\Spread_\Pro\sim M^{-3}$, while the rotating and snake
orders keep their $M^{-2}$ bulk term whenever $f'(0)\ne0$.
\item Fixing the number of rounds to a multiple of $n^{j}$ raises $\nu$ and,
by Eq.~\eqref{eq:boundary_law}, the Prouhet exponent to at least $j+2$. The
rotating and snake orders do not benefit, since their bulk term does not depend
on $M \bmod n^j$.
\item For linear values ($f'(0)=f'(1)$) the Prouhet and rotating orders
coincide at leading order, and the snake is better for $n\ge4$: the worst-case
ratio is $(n-1)/\lfloor n^2/4\rfloor$.
\item When $f'(0)=f'(1)=0$ the leading terms of the rotating and snake orders
vanish too, and all three orders reach $M^{-3}$; the profile $(1+\cos\pi x)/2$ is
an example, and there the snake is by far the best (see below).
\end{enumerate}

\paragraph*{Profiles symmetric about the middle of the game.}
If $f(x)+f(1-x)$ is constant, as for $(1+\cos\pi x)/2$ or $1-x$, every odd
derivative of $f$ takes the same value at both ends, so every bulk term of the
snake order vanishes, at all orders; only the boundary terms of
Eq.~\eqref{eq:snake_gains} remain. For the cosine profile, in addition,
$f'(0)=f'(1)=0$ and $f''(1)=-f''(0)=\pi^2/2$, which leaves
\begin{equation}\label{eq:snake_cos}
\Spread_\snk(M)=\frac{\pi^2}{2M^3}\times
\begin{cases}n(n-1), & R\ \text{even},\\
c^2-u_{\min}^2, & R\ \text{odd},\end{cases}
\end{equation}
up to a relative correction $O(1/M)$, with $c=(n-1)/2$ and $u_{\min}^2=0$ for
odd $n$, $1/4$ for even $n$. The coefficient grows like $n^2$. For the Prouhet
order the same profile has $\ell^\ast=2$ unless $n^3\mid M$, and
Eq.~\eqref{eq:boundary_law} gives $n\pi^2 I_2(M)/(2M^3)$, so the snake wins by a
factor of order $I_2/(n-1)$, which grows like $n^3$ (Table~\ref{tab:Iell}).
Numerically, the worst-case snake spread over $R\in(2048,4096]$ is
smaller than the Prouhet one by factors of 4 to 800 for $n=2$ to $10$, and
smaller than the rotating one by factors of 1 to 80 (over $R\in(256,512]$, the
window of Fig.~\ref{fig:phase}, the factors are 4 to 860 and 1 to 76.5).
Eq.~\eqref{eq:snake_cos} matches the exact spread to within $1/M$ for $n\le10$
and $R\le2048$, and Eq.~\eqref{eq:snake_gains} matches the exact gains of
$e^{-x}$, $e^{-5x}$ and the cosine profile with an error $O(M^{-3})$.

For odd $R$ there is more: the gains of players $i$ and $n-1-i$ are then exactly
equal, so for $n=2$ the snake order is exactly fair (the spread computed is at the
rounding level, $10^{-19}$).
\begin{proposition}[Mirror players]\label{prop:mirror}
Let $R$ be odd and $f(x)=a+\sum_m b_m\cos(m\pi x)$, a finite sum over odd
$m<R$. Then the snake order gives $G_i(M)=G_{n-1-i}(M)$ for every $i$.
\end{proposition}
\begin{proof}
Let $d(k)$ be the indicator of player $i$ minus that of player $n-1-i$ at pick
$k$. Moving one round forward swaps the two players, so $d(k+n)=-d(k)$: $d$ has
period $2n$ and contains only the harmonics $e^{i\pi jk/n}$ with $j$ odd. Every
round contains both players, so $\sum_{k<M}d(k)=0$, which removes $a$. For the cosine terms we need
$\sum_{k<M}e^{i\pi k(j/n\pm m/M)}$, a geometric sum whose ratio is not 1 (because
$0<jR\pm m<2M$) and whose $M$-th power is $e^{i\pi(jR\pm m)}=1$ (because $jR$ and
$m$ are both odd). Every such sum vanishes.
\end{proof}
The finiteness of the sum matters: $1-x$ has infinitely many odd harmonics, the
ones with $m$ near $jR$ alias, and the snake order is not exactly fair for linear
values.

\subsection{Profiles singular at the first pick}\label{sec:heavy}
The expansion~\eqref{eq:taylor_end} assumes $f$ smooth on the whole of $[0,1]$.
When the values change on the scale of a single pick at the start of the game,
the first picks dominate instead. We write the values as
\begin{equation}\label{eq:singular}
v_k=a_M\,w(k)+f_r(k/M),
\end{equation}
where $f_r\in C^1([0,1])$ with $f_r''\in L^1(0,1)$ is the regular part, and the
singular part $w$, a function of the pick index, has differences
$|w(k+1)-w(k)|\le C(k+1)^{\beta-1}$ and second differences
$|w(k+2)-2w(k+1)+w(k)|\le C(k+1)^{\beta-2}$ for some $\beta<1$. Examples:
$e^{-5\sqrt{x}}$ has $w(k)=\sqrt k$, $a_M=-5M^{-1/2}$ and $\beta=\tfrac12$. The
expected order statistics of $M$ exponential draws are $v_k=H_M-H_k$ ($H$ the
harmonic numbers), so $w=H_k$, $a_M=-1$ and $\beta=0$. For the scale-free values
$(k+1)^{-\alpha}$, $a_M=1$ and $\beta=-\alpha$. For the order statistics of a
Pareto law with tail index $a>1$,
$v_k=a_M\,\Gamma(k+1-1/a)/\Gamma(k+1)$ with $a_M=\Gamma(M+1)/\Gamma(M+1-1/a)\sim M^{1/a}$,
so $\beta=-1/a$.

We call an order \emph{balanced} if, for some $b$, every aligned block of $b$
rounds gives all players the same sum of positions. The rotating and Prouhet
orders are balanced with $b=n$ (each player takes each position once; for the
Prouhet order this follows from the Remark in Sec.~\ref{sec:orders}); the snake
is balanced with $b=2$; the fixed cycle is not balanced.

\begin{proposition}[Lattice constant]\label{prop:lattice}
For a balanced order let $Z_i(M)=\sum_{k<M,\ \sigma(k)=i}w(k)$. The limits
$D_{ij}=\lim_{M\to\infty}[Z_i(M)-Z_j(M)]$ exist, and with
$K_\sigma[w]=\max_{i,j}D_{ij}$,
\begin{multline}\label{eq:lattice}
\max_iG_i-\min_iG_i=|a_M|\,K_\sigma[w]\\
+O\bigl(|a_M|M^{\beta-1}\bigr)+O(M^{-1}).
\end{multline}
\end{proposition}
\begin{proof}
Take a block of $b$ rounds starting at pick $m$ and write
$w(m+t)=w(m)+t\,[w(m+1)-w(m)]+\rho_t$ with $|\rho_t|\le\tfrac12 t^2C(m+1)^{\beta-2}$.
Every player gets $b$ picks in the block, so the first term contributes
equally to all; the values of $t$ a player gets add up to $nb(b-1)/2$ plus the
player's sum of positions, which is the same for all by balance. The block
therefore adds at most $(bn)^3C(m+1)^{\beta-2}$ to any $Z_i-Z_j$. These
contributions are summable for $\beta<1$, which gives the limits, and their
tail beyond $M$ is $O(M^{\beta-1})$, as is the contribution of an incomplete last
block, whose picks differ by at most $bn\,C\,M^{\beta-1}$ within a round. For the
regular part, the same argument with $f_r(y+\tau)-f_r(y)-\tau f_r'(y)$ bounded by
$\tau\int_y^{y+\tau}|f_r''|$ gives a total of at most $(bn)^2\|f_r''\|_1/M$, and
the incomplete block adds $O(bn\|f_r'\|_\infty/M)$.
\end{proof}

The spread is $\Spread=n\,(\max_iG_i-\min_iG_i)/T$, so for every balanced order its
exponent is set by $a_M$ and by the total $T$ alone: by the type of singularity,
not by the order, which only sets the constant $K_\sigma[w]$. (The proposition
says nothing about orders that are not balanced, apart from the fixed cycle
below. A balanced order could beat the exponent only by making $K_\sigma[w]$
vanish, which needs an order tuned to $w$; the behind-first rule of
Sec.~\ref{sec:adaptive} is tuned to the values in this sense.) This gives, with
$0<\beta<1$ in the first line,
\begin{equation}\label{eq:singular_cases}
\Spread\simeq nK_\sigma\times\begin{cases}
|A|/(\bar f M^{1+\beta}), & f=f(0)+Ax^\beta+\dots,\\
1/M, & \text{exp.\ order stat.},\\
(1-\alpha)\,M^{\alpha-1}, & (k+1)^{-\alpha},\ \alpha<1,\\
1/\ln M, & (k+1)^{-1},\\
1/\zeta(\alpha), & (k+1)^{-\alpha},\ \alpha>1,\\
\tfrac{a-1}{a}\,M^{1/a-1}, & \text{Pareto}(a)\ \text{order stat.},
\end{cases}
\end{equation}
The fixed cycle differs only for $\beta\ge0$. For $\beta<0$ the differences of $w$
are summable without any pairing, so it obeys Eq.~\eqref{eq:lattice} with its own
constant. For $\beta=0$ with $w(k+1)-w(k)\sim1/k$ its range grows like
$\tfrac{n-1}{n}\ln M$, so $\Spread_\cyc\sim(n-1)\ln M/M$. For $0<\beta<1$ it keeps
the regular law~\eqref{eq:cyclic}.

These formulas explain the exponents measured in Table~\ref{tab:exponents}: $-1.45$ to $-1.48$ for
$e^{-5\sqrt x}$ against $-1.5$ for all balanced orders, $-1.0$ for the fixed cycle;
$-1.00$ for exponential order statistics against $-0.87$ for the fixed cycle, the
local slope of $\ln M/M$; and $-0.13$ to $-0.15$ ($-0.11$ to $-0.16$ for $n=2$ to
10), the local slope of $1/\ln M$, for $1/k$ and every order. The measured slopes for $e^{-5\sqrt x}$ fall short of $-1.5$
because the corrections in Eq.~\eqref{eq:lattice} are of relative order
$M^{\beta-1}=M^{-1/2}$. We computed $K_\sigma$ for every case of
Eq.~\eqref{eq:singular_cases} with $\alpha\in\{\tfrac12,1,2\}$ and $a=1.5$, for
$n\in\{2,3,5,10\}$ and the four fixed orders. The exact range divided by
$|a_M|K_\sigma$ is within $2\times10^{-4}$ of 1 at $R=4096$ for every balanced order
and every case except $e^{-5\sqrt x}$. There it is 0.976 to 0.983 for the rotating
and snake orders, and it halves its distance to 1 each time $R$ grows by 4, as
expected; for the Prouhet order it is 0.9993 to 1.004. For the fixed cycle at
$\beta<0$ the convergence is slower, with relative corrections $O(M^\beta)$ (0.992
to 0.996 for $(k+1)^{-1/2}$). The
constants $K_\sigma$ of the balanced orders differ by up to a factor of 1.3. None is the
smallest in every case: the Prouhet order has the smallest for $e^{-5\sqrt x}$ and
for $n=2$, the snake for most of the other cases.

No order can do better than its first round allows. Let player $a$ pick first in
round 0 and player $b$ last, so that $G_a-G_b=v_0-v_{n-1}$ after that round. In
round $r\ge1$ the gap can shrink by at most $v_{nr}-v_{nr+n-1}$, so
\begin{proposition}[Round bound]\label{prop:round_bound}
For every order in which each player picks once per round, adaptive or not,
\begin{equation}\label{eq:round_bound}
\max_iG_i-\min_iG_i\ \ge\ (v_0-v_{n-1})-\sum_{r=1}^{R-1}\bigl(v_{nr}-v_{nr+n-1}\bigr).
\end{equation}
\end{proposition}
For values scaled with the game, $v_k=f(k/M)$ or $\beta\ge0$, the right-hand side is
negative for large $M$ and the bound is empty. For scale-free and heavy-tailed values it is
not: for $(k+1)^{-1}$, $(k+1)^{-2}$ and Pareto(1.5) order statistics it is positive
for every $n$ we tried ($2,3,5,10$), and for $(k+1)^{-1/2}$ when $n\ge3$. Then no
round-based order, adaptive or not,
beats the scaling of Eq.~\eqref{eq:singular_cases}; for $1/k$ the spread decays
only like $1/\ln M$ whatever such order is used. The bound can be attained. Take the adaptive
\emph{behind-first} rule, in which the players of each round move in increasing
order of their current gain. For $n=2$ it attains the bound whenever its
catch-up phase lasts to the end of the game (Proposition~\ref{prop:lock} below).
Numerically, at $R=1024$ it attains the bound exactly for
$(k+1)^{-2}$, for $(k+1)^{-1}$ at $n\le5$ and for Pareto(1.5) at $n\le3$, and to
within $0.4\%$ for the remaining $n$; for $(k+1)^{-1/2}$ it stays 7 to 32\% above
the bound. Where the bound is empty, the behind-first rule does far better than the
four fixed orders: at $R=1024$ its range of gains is $10^{-5}$ against $0.07$ to $0.11$
for $e^{-5\sqrt x}$, $5\times10^{-7}$ to $8\times10^{-4}$ against $0.6$ to $2.4$ for exponential
order statistics, and $5\times10^{-13}$ against $0.2$ for $(k+1)^{-1/2}$ at $n=2$. The
next subsection explains why.

\subsection{The behind-first rule}\label{sec:adaptive}
The behind-first rule was proposed by Anbarci, Sun and \"Unver for penalty
shootouts between two teams: the team that is behind kicks first in the next
round~\cite{anbarci2021designing}. We use its natural $N$-player version, in which
the players of each round pick in increasing order of their current gain, ties
broken by index; this tie rule is ours (the shootout versions alternate or mirror
the order when the score is tied~\cite{brams2018making,csato2022fairness}). It needs
the gains to be public and is a relative of the catch-up
rule~\cite{brams2018making}, which looks only at the previous round, and of the
game Catch-Up, in which a player keeps picking until their score reaches the
opponent's~\cite{isaksen2015catchup}. For two players picking
one at a time, Cooper and Dutle showed that the greedy rule ``the player less
likely to win moves next'' produces the Thue--Morse order~\cite{cooper2013greedy};
here the rule acts once per round, for any $n$. Started after a wrong prefix, the
greedy duel does not return to the Thue--Morse order: it cancels the low moments
of the advantage and then repeats a single Thue--Morse block, whose length, a
power of 2, is bounded by $4^{k+1}$ for a prefix of $k$
shots~\cite{khovanova2026fair}, so the sequence keeps a memory of its start. The behind-first rule acts on the realized gains
instead, and once its catch-up phase ends the final spread no longer depends on
the first picks (Proposition~\ref{prop:lock} below). Behind-first and catch-up rules
for shootouts are compared in Ref.~\cite{csato2022fairness}, which finds that they
give the same winning probabilities in its model.
With common values known before the game, the sequence of turns the rule
produces is determined by the values and could be written down in advance: it is
then a fixed order tuned to the values, and this is how it escapes
Proposition~\ref{prop:lattice}. What the rule adds is that it needs no advance
knowledge of the values, only of the gains so far, which is what counts when the
values are random (Sec.~\ref{sec:random}) or revealed round by round
(Sec.~\ref{sec:draft}).
Let $D_r$ be the range of the gains after $r$ rounds and
$\delta_r=v_{nr}-v_{nr+n-1}$ the spread of the values of round $r$.

\begin{lemma}[Contraction]\label{lem:contraction}
Under the behind-first rule $D_{r+1}\le\max(D_r,\delta_r)$, and for $n=2$,
$D_{r+1}=|D_r-\delta_r|$.
\end{lemma}
\begin{proof}
Sort the players by gain, $g_1\le\dots\le g_n$; they receive
$w_1\ge\dots\ge w_n$. For $j<k$ the new difference is
$(w_j-w_k)-(g_k-g_j)$, a difference of two numbers in $[0,\delta_r]$ and
$[0,D_r]$. For $n=2$ the only pair is $j=1$, $k=2$.
\end{proof}
Hence $D_R\le\max_r\delta_r$: for any profile with bounded slope, the rule is
never worse than $\Spread\le n(n-1)\|f'\|_\infty/(\bar fM^2)$, whatever the
interior of the profile does. For two players the dynamics is explicit.

\begin{proposition}[Catch-up and lock, $n=2$]\label{prop:lock}
(i) While $D_r>\delta_r$, $D_{r+1}=D_r-\delta_r$: the leader's margin is worn down
by the within-round differences. If this lasts to the end of the game, $D_R$
equals the round bound~\eqref{eq:round_bound}, which is therefore attained.
(ii) If $D_r\le\delta_{r-1}$ then $D_{r+1}\le\max(\delta_r,\delta_{r-1}-\delta_r)$. In
particular, if $D_{r_1}\le\delta_{r_1-1}$ and $\delta_{r-1}\le2\delta_r$ for all
$r\ge r_1$, then $D_r\le\delta_{r-1}$ for all $r\ge r_1$, and the final range is at
most $v_{M-2}-v_{M-1}$.
\end{proposition}
\begin{proof}
(i) is Lemma~\ref{lem:contraction}, and summing it from $r=1$, where
$D_1=v_0-v_1$, gives Eq.~\eqref{eq:round_bound} with equality. (ii) If
$D_r\le\delta_r$, then $D_{r+1}=\delta_r-D_r\le\delta_r$. Otherwise
$D_{r+1}=D_r-\delta_r\le\delta_{r-1}-\delta_r$, which is at most $\delta_r$ when
$\delta_{r-1}\le2\delta_r$.
\end{proof}

\begin{figure}[t]
  \centering
  \includegraphics[width=\columnwidth]{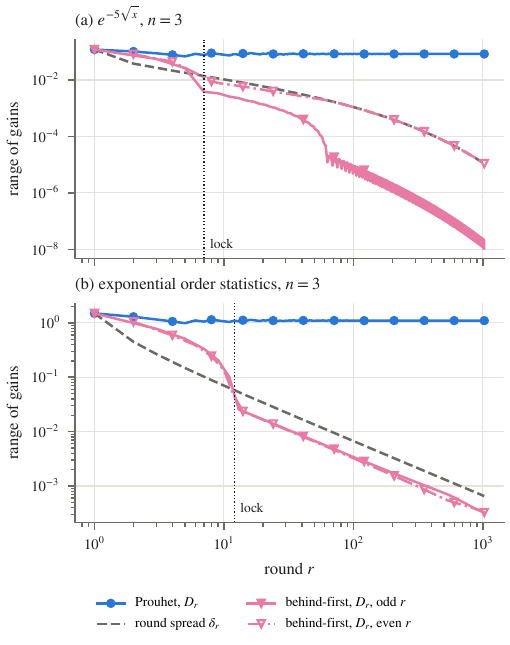}
  \caption{Catch-up and lock under the behind-first rule, $n=3$, one game of
  $R=1024$ rounds. Range of the gains $D_r$ after $r$ rounds under the
  behind-first rule (after odd and after even rounds, drawn apart because the
  rule pairs consecutive rounds), the spread $\delta_r$ of the values of round
  $r$, and $D_r$ under the Prouhet order. The dotted line marks the round from
  which $D_r\le\delta_{r-1}$ holds to the end. (a) $f(x)=e^{-5\sqrt x}$;
  (b) expected order statistics of exponential values.}
  \label{fig:bf_dynamics}
\end{figure}

For a smooth profile, $D_1=\delta_0$ and $\delta_r\simeq|f'(x_r)|/M$ changes slowly,
so the gap locks at once and the final range is $v_{M-2}-v_{M-1}\simeq|f'(1)|/M$:
$\Spread_{\rm BF}\lesssim2|f'(1)|/(\bar fM^2)$, the boundary law of the Prouhet order
for $\nu=1$. When $f'(1)=0$ the condition $\delta_{r-1}\le2\delta_r$ fails only in the
last few rounds, and the final range is still of the order of the last
$\delta_r$, i.e.\ $M^{-\ell^\ast}$. The singular start of the game drops out: for
$e^{-5\sqrt x}$ and for exponential order statistics, the condition fails only in
the first rounds, and the catch-up phase ends early because $\sum_r\delta_r$ soon
exceeds $D_1$ (for $e^{-5\sqrt x}$, $D_1\to0$ while $\sum_r\delta_r$ is of order 1; for
exponential order statistics, $D_1=1$ while $\sum_r\delta_r$ grows like $\ln M$). The
rule then reaches the boundary law $M^{-2}$ where every fixed order is stuck at
$M^{-(1+\beta)}$. The round bound of
Proposition~\ref{prop:round_bound} is the opposite case, where the catch-up phase
never ends. Figure~\ref{fig:bf_dynamics} shows the two phases in one game of 1024
rounds for $n=3$: the margin of the first picks is worn down within 7 rounds for
$e^{-5\sqrt x}$ and within 12 for exponential order statistics, after which $D_r$
stays at or below $\delta_{r-1}$ and ends at $10^{-5}$ and $3\times10^{-4}$, while
under the Prouhet order the range settles within a few rounds at 0.08 and 1.1,
about 70\% of its value after the first round, and stays there.

For $n\ge3$ Lemma~\ref{lem:contraction} alone gives only $D_R\le\max_r\delta_r$, but
the same picture holds numerically. Over every $R\in(512,1024]$ and for
$n\in\{2,3,5,10\}$, the worst case of $D_R/(v_{M-n}-v_{M-1})$ is $0.997$ to $1$ for
$1-x$, $e^{-x}$, $e^{-5x}$ and $e^{-5\sqrt x}$, and $1$ to $1.33$ for $(1-x)^2$, whose
gaps vanish at the end; it is smaller for concave profiles and for exponential
order statistics, as explained below. The transients can be long: the slope of
$-4.6$ measured for $e^{-5\sqrt x}$ in Table~\ref{tab:exponents} belongs to its
catch-up phase. For convex profiles we prove below (Theorem~\ref{thm:bf}) that
\begin{equation}\label{eq:bf_law}
\Spread^\ast_{\rm BF}\simeq\frac{n\,(v_{M-n}-v_{M-1})}{T}
\simeq\frac{n(n-1)\,|f'(1)|}{\bar f\,M^2},
\end{equation}
and it matches the worst case over $R\in(512,1024]$ for $e^{-x}$ to four digits
for every $n\le7$. Compared with the worst case of the Prouhet order,
$n\lfloor n^2/4\rfloor|f'(1)|/(\bar fM^2)$, the ratio is $(n-1)/\lfloor n^2/4\rfloor$: the
two are equal for $n\le3$, and the behind-first rule is better by a factor of
about $n/4$ for larger $n$. The two orders respond differently to the number of rounds. When $R$ is a
multiple of $n$, the Prouhet order gains a full power of $M$ for every $n$. The
behind-first rule gains instead at every even $R$, for any $n$; for odd $n$ the
multiples of $n$ include odd $R$, which set the worst case (for $e^{-x}$ at
$n=3,5,7$ its worst case over multiples of $n$ is unchanged). The reason is that,
once the gains are nearly tied, the rule pairs consecutive rounds as the snake
does.

\begin{proposition}[Pairs of rounds]\label{prop:pairs}
Let $g_1\le\dots\le g_n$ be the gains before round $r$ and $w_1\ge\dots\ge w_n$ its
values, and suppose that $g_{j+1}-g_j<w_j-w_{j+1}$ for every $j$; this holds in
particular if $D_r<\gamma_r$, the smallest gap between consecutive values of round
$r$. Then $D_{r+1}=\delta_r-D_r$, and the players pick in round $r+1$ in the reverse
of their order in round $r$. The player in position $j$ of round $r$
receives $s_j=v_{nr+j-1}+v_{nr+2n-j}$ over the two rounds, and
$s_1-s_n=\delta_r-\delta_{r+1}$. If the values of the two rounds are convex
(non-negative second differences), $D_{r+2}\le\max(D_r,\delta_r-\delta_{r+1})$;
if they are concave, $D_{r+2}=D_r+\delta_{r+1}-\delta_r$.
\end{proposition}
\begin{proof}
Here $w_j=v_{nr+j-1}$. For $j<k$,
$(g_j+w_j)-(g_k+w_k)=\sum_{i=j}^{k-1}[(w_i-w_{i+1})-(g_{i+1}-g_i)]>0$, so after round $r$
the order by gain is reversed: the largest gain is $g_1+w_1$, the smallest
$g_n+w_n$, so $D_{r+1}=\delta_r-(g_n-g_1)$; and the player in position $j$ takes position
$n+1-j$ in round $r+1$, with value $v_{n(r+1)+n-j}$. Then
$s_j-s_{j+1}=(v_{nr+j-1}-v_{nr+j})-(v_{nr+2n-j-1}-v_{nr+2n-j})$ is a difference
of first differences taken symmetrically about the middle of the two rounds:
it is $\ge0$ for convex values and $\le0$ for concave ones, and the sum over $j$
gives $s_1-s_n$. In the convex case $s$ is ordered opposite to $g$ and the
argument of Lemma~\ref{lem:contraction} gives the bound; in the concave case
both are ordered the same way, and the ranges add.
\end{proof}
Applied to every pair of rounds from $D_0=0$, the proposition gives the law for
convex profiles.

\begin{theorem}[Behind-first, convex values]\label{thm:bf}
Let the values be convex, and let $\eta=\max_q(\delta_{2q}-\delta_{2q+1})$. If
$\eta<\gamma_r$ for every round $r$, then for every $R$
\begin{equation}\label{eq:bf_parity}
\begin{aligned}
D_R&\le\eta, && R\ \text{even},\\
D_R&=\delta_{R-1}-D_{R-1}\in[\delta_{R-1}-\eta,\,\delta_{R-1}], && R\ \text{odd}.
\end{aligned}
\end{equation}
For $v_k=f(k/M)$ with $f\in C^2([0,1])$ convex and $f'<0$, $\gamma_r\ge\min|f'|/M$ and
$\eta\le n(n-1)\|f''\|_\infty/M^2$, so the hypothesis holds for
$M>n(n-1)\|f''\|_\infty/\min|f'|$, and
$\Spread_{\rm BF}=n(n-1)|f'(1)|/(\bar fM^2)+O(M^{-3})$ at odd $R$ and $O(M^{-3})$ at
even $R$. In particular Eq.~\eqref{eq:bf_law} holds.
\end{theorem}
\begin{proof}
By induction over pairs, starting from $D_0=0\le\eta$ (convex values make
$\delta_r$ non-increasing, so $\eta\ge0$). If $D_{2q}\le\eta<\gamma_{2q}$, Proposition~\ref{prop:pairs}
gives $D_{2q+1}=\delta_{2q}-D_{2q}$ and
$D_{2q+2}\le\max(D_{2q},\delta_{2q}-\delta_{2q+1})\le\eta$. For the profile bounds,
every gap $v_k-v_{k+1}$ is $|f'(\xi)|/M$ for some $\xi$, and $\delta_r-\delta_{r+1}$ is
a sum of $n-1$ differences between first differences $n$ picks apart, each at
most $n\|f''\|_\infty/M^2$. Finally $\delta_{R-1}=v_{M-n}-v_{M-1}=(n-1)|f'(1)|/M+O(M^{-2})$
and $T=M\bar f+O(1)$.
\end{proof}

The sufficient condition $\eta<\gamma_r$ is conservative: in the runs above it is
needed only at the even rounds, where it holds at every round for $e^{-x}$ and
$e^{-5x}$, $n=3,5,7$, even at values of $M$ below the threshold of the theorem.
Numerically the even-$R$ range is also smaller than $\eta$: it is $0.62$ to $1$
times the end value $n(n-1)|f''(1)|/M^2$, not the maximum over the game, so the
gap at the level of pairs locks to the current $\delta_r-\delta_{r+1}$, as in
Proposition~\ref{prop:lock}. For linear values $\delta_r$ is constant, $\eta=0$, and
the rule is exactly fair at every even $R$, for every $n$. In its locked phase the
behind-first rule is a snake whose direction, at the start of each pair of
rounds, is set by the current gains. For odd $n$, both orders gain when $R$ is a
multiple of $2n$.

\paragraph*{Concave values and staircases.} For concave values the rule is the
snake itself.
\begin{proposition}[Concave values]\label{prop:concave}
If the gaps $v_k-v_{k+1}$ are positive and increase strictly with $k$, then for every $n$ and $M$ the
behind-first rule plays the snake order: every round is played in the reverse of
the previous one. Hence $D_{r+1}=\delta_r-D_r$ for every $r$,
$D_{2q}=\sum_{p<q}(\delta_{2p+1}-\delta_{2p})$, and the spread is that of the snake,
Eq.~\eqref{eq:snake}.
\end{proposition}
\begin{proof}
Let $x(r)$ be the gaps of the sorted gains before round $r$ and $e(r)$ those of
its values, $e_j(r)=v_{nr+j-1}-v_{nr+j}$. We show $x_j(r)<e_j(r)$ for all $j$ and
$r$. It holds at $r=0$, where $x=0<e$. If it holds at round $r$,
Proposition~\ref{prop:pairs} applies, the order is reversed, and the new gaps are
$x_k(r+1)=e_{n-k}(r)-x_{n-k}(r)\le e_{n-k}(r)=v_{nr+n-k-1}-v_{nr+n-k}$, which is
smaller than $e_k(r+1)=v_{n(r+1)+k-1}-v_{n(r+1)+k}$ because the gaps increase and
$n(r+1)+k-1>nr+n-k-1$.
\end{proof}
For a smooth concave profile the two parities give
$D_R\simeq(n-1)(|f'(1)|\mp|f'(0)|)/(2M)$, the two signs of Eq.~\eqref{eq:snake}; for
$1-x^2$, with $f'(0)=0$, both are half of $\delta_{R-1}$.

In every regime met so far, then, $D_r+D_{r+1}=\delta_r$: the rounds alternate
between the two parities, and the regimes differ only in how the sum is split
between them. A third split appears for linear values within a round.
\begin{proposition}[Staircases]\label{prop:staircase}
Let the values of round $r$ be equally spaced, $w_j=w_1-(j-1)e$, and suppose that
before the round $k$ players have equal gains and the others lie above them at
$e,2e,\dots,(n-k)e$. Then after the round $n-k+1$ players have equal gains and the
others lie above them at $e,\dots,(k-1)e$.
\end{proposition}
\begin{proof}
In increasing order of gain the $i$-th player receives $w_1-(i-1)e$. The $k$ tied
players end at $w_1,w_1-e,\dots,w_1-(k-1)e$ above their common gain, and the player
at height $(i-k)e$, $i>k$, ends at $w_1-(k-1)e$, the same for all of them and for
the $k$-th tied player.
\end{proof}
The staircases with $k$ and $n+1-k$ tied players therefore alternate, with
$D_r+D_{r+1}=(n-1)e=\delta_r$. The pair $k\in\{1,n\}$ is the lock of
Theorem~\ref{thm:bf} ($D$ alternating between $0$ and $\delta$); at the other end,
$k=(n+1)/2$ is a fixed point for odd $n$, with $D=\delta/2$ at every round, and
$k=n/2,n/2+1$ alternate for even $n$, with $D$ alternating between
$\tfrac{n-2}{2(n-1)}\delta$ and $\tfrac{n}{2(n-1)}\delta$. The worst case over stopping
times, $\max(D_{\rm even},D_{\rm odd})$, is $\delta$ in the lock and about $\delta/2$ in
the central staircase. Which staircase the rule settles in depends on how the
game starts.
The three regimes all occur. Within one game of 1024 rounds, the rule plays
the snake in every round for $1-x^2$, $\sqrt{1-x}$ and, although its second half is
convex, for $(1+\cos\pi x)/2$; it locks from the tied start, with $D$ near zero at
even rounds, for $1-x$, $e^{-x}$, $e^{-5x}$ and $(1-x)^2$. The profiles that are
singular at the first pick leave the catch-up phase in other states: for
$e^{-5\sqrt x}$ the lock with the opposite parity at $n=2,3$ and the central staircase
at $n=5,10$ (sorted gaps $0,0,e,e$ and $0^4,e^5$), and for exponential order
statistics staircases at $n\ge3$. Over all game lengths the worst case is set by
the games that end in the lock, which is why it stays at $0.997$ to $1$ for
$e^{-5\sqrt x}$ although its median is $0.5$ for $n\ge3$. For the concave profiles it is the
snake's: $0.50$ for $1-x^2$ and $0.65$ to $0.71$ for $\sqrt{1-x}$; for exponential
order statistics it is $0.50$ to $0.86$ at $n\ge3$; for the cosine profile it is
$1/(n+1)$ of the last round's spread (Proposition~\ref{prop:cosine} below). So
Eq.~\eqref{eq:bf_law} is an upper envelope, up to a factor of at most $1.33$ when
the gaps vanish at the end of the game: the rule does no worse than the
end-of-game law, and better where the values are concave or the game ends in a
staircase. Proposition~\ref{prop:concave} does not cover the cosine profile,
whose gaps decrease in its second half, but its gaps are a sampled sine, which
allows an exact treatment.
\begin{proposition}[Cosine values]\label{prop:cosine}
Let $v_k=[1+\cos(k\phi)]/2$ with $\phi=\pi/M$ and $M=nR$, $R\ge2$. For every $n$ and
$R$ the behind-first rule plays the snake order. At even $R$ the final range is
\begin{equation}\label{eq:bf_cos}
\begin{split}
D_R&=\frac{2\sin^2(\phi/2)}{\sin n\phi}\sum_{m=1}^{n-1}\sin m\phi,\\
\frac{D_R}{\delta_{R-1}}&=\frac1{n+1}+O(M^{-2}),
\end{split}
\end{equation}
and at odd $R$, $D_R/\delta_{R-1}$ tends to $(n-1)/[4n(n+1)]$ for odd $n$ and to
$(n-2)/[4(n^2-1)]$ for even $n$, so that the worst case over $R$ is $1/(n+1)$ of
the last round's spread.
\end{proposition}
\begin{proof}
The gaps are $d_k=v_k-v_{k+1}=\sin(\phi/2)\sin[(k+\tfrac12)\phi]$. Label the
players by their position in round 0, let them play the snake, and let
$\Delta_j(q)=G_{j+1}-G_j$ after $2q$ rounds. Each pair of rounds $p$ adds
$d_{2np+2n-j-1}-d_{2np+j-1}=2\sin(\phi/2)\sin[(n-j)\phi]\cos[(2np+n-\tfrac12)\phi]$,
and the sum of these cosines in arithmetic progression gives
\begin{equation*}
\Delta_j(q)=\frac{2\sin(\phi/2)\sin[(n-j)\phi]}{\sin n\phi}\,
\sin(nq\phi)\cos[(nq-\tfrac12)\phi],
\end{equation*}
which is non-negative for $2q\le R$, since $nq\phi\le\pi/2$. Before every even round
the gains therefore increase with $j$, and the rule, with ties broken by index,
plays the round in the order of the snake. Before round $2q+1$ the gains are
$G_j+v_{2nq+j-1}$, and the rule reverses the order, as the snake does, exactly when
they decrease strictly in $j$, that is, when
$F_j(q)=d_{2nq+j-1}-\Delta_j(q)>0$ for $1\le j\le n-1$ and $2q\le R-2$. As a function of
$w=(2nq-\tfrac12)\phi$, and with $\lambda_j=\sin[(n-j)\phi]/\sin n\phi>0$,
\begin{equation*}
F_j=\sin\tfrac{\phi}{2}\,\bigl\{\sin(w+j\phi)-\lambda_j\bigl[\sin w+\sin\tfrac{\phi}{2}\bigr]\bigr\},
\end{equation*}
which has the form $K\sin(w+\psi)-C$ with $C=\lambda_j\sin^2(\phi/2)>0$, on the
interval $-\phi/2\le w\le\pi-(2n+\tfrac12)\phi$, whose length is less than $\pi$. At
its ends,
\begin{align*}
F_j&=\sin\tfrac{\phi}{2}\,\sin[(j-\tfrac12)\phi],\\
F_j&=\frac{\sin(\phi/2)}{\sin n\phi}\bigl\{\sin[(n+\tfrac12)\phi]\sin j\phi\\
&\qquad\qquad-\sin[(n-j)\phi]\sin\tfrac{\phi}{2}\bigr\},
\end{align*}
both positive, because $\phi/2<j\phi<\pi/2$ and
$(n-j)\phi<(n+\tfrac12)\phi<\pi-(n-j)\phi$. Then $K\sin(w+\psi)>C>0$ at both ends,
so the interval lies within one half-period of the sine, where $F_j$ is concave;
hence $F_j>0$ on the whole interval, and the rule plays the snake. At even $R$,
$D_R=\sum_j\Delta_j(R/2)$, which is Eq.~\eqref{eq:bf_cos}; with
$\delta_{R-1}=\sin(\phi/2)\sum_{i=1}^{n-1}\sin[(i+\tfrac12)\phi]$, the ratio is
$\tfrac12n(n-1)/[\tfrac12(n^2-1)n]=1/(n+1)$ to leading order. At odd $R$ the last round
is played in the order of the snake's even rounds, and the consecutive gains
after it differ by $\Delta_j-d_{M-n+j-1}=(n-2j)\phi\sin(\phi/2)/(2n)+O(M^{-3})$; the
gains thus form a tent, of height $(n-1)^2/(8n)$ for odd $n$ and $(n-2)/8$ for
even $n$ in units of $\phi\sin(\phi/2)$, against $\delta_{R-1}\simeq(n^2-1)\phi\sin(\phi/2)/2$.
\end{proof}
The tent is symmetric, $G_i=G_{n-1-i}$, as Proposition~\ref{prop:mirror} requires
of the snake at odd $R$, and for $n=2$ the odd-$R$ range vanishes.

The proofs cover two players (Proposition~\ref{prop:lock}), convex values with
$f'<0$ (Theorem~\ref{thm:bf}), strictly concave values
(Proposition~\ref{prop:concave}) and the cosine profile
(Proposition~\ref{prop:cosine}). The numerical evidence suggests that the law
holds beyond them.
\begin{conjecture}[End-of-game law]\label{conj:bf}
Let the values be positive, decreasing and of the form~\eqref{eq:singular} with
$\beta\ge0$. For every $n\ge2$ there is a constant $C$ such that, for all large
$M$, the behind-first rule gives $D_R\le C\,(v_{M-n}-v_{M-1})$ at every $R$, so that
$\Spread^\ast_{\rm BF}\le C\,n\,(v_{M-n}-v_{M-1})/T$.
\end{conjecture}
In every case tested, $R\in(512,1024]$, $n=2,3,5,10$ and the profiles $1-x$,
$1-x^2$, $\sqrt{1-x}$, $(1-x)^2$, $e^{-x}$, $e^{-5x}$, $e^{-5\sqrt x}$, the cosine and
exponential order statistics, $C=4/3$ suffices; the largest ratio, $1.33$, is that
of $(1-x)^2$ at $n=2$. Open are $n\ge3$ with a singular part ($e^{-5\sqrt x}$,
exponential order statistics), where the end of the catch-up phase is proved only
for $n=2$; convex profiles with $f'(1)=0$, for which the hypothesis of
Theorem~\ref{thm:bf} fails at the end of the game; and profiles that are neither
convex nor concave. The restriction $\beta\ge0$ is needed: for the scale-free and
heavy-tailed values of Sec.~\ref{sec:heavy} the round bound
(Proposition~\ref{prop:round_bound}) keeps the spread far above this law.

\subsection{Aperiodic-sequence viewpoint: multipoles}\label{sec:physics}
The Prouhet order is the fixed point of the substitution
$a\mapsto a\,(a+1)\cdots(a+n-1)$ (mod $n$), the $n$-letter version of
$A\mapsto AB$, $B\mapsto BA$ (Lemma~\ref{lem:self} with $L=1$). Its substitution
matrix is the all-ones matrix, with eigenvalues $n$ and $0$, so the wandering
exponent $\omega=\ln|\lambda_2|/\ln\lambda_1$ of the letter counts is $-\infty$:
the case of bounded fluctuations in Luck's classification of aperiodic
modulations~\cite{luck1993classification,hermisson1997aperiodic}, as for Thue--Morse. Here
this does not tell the orders apart, since every order in which each player
picks once per round has letter counts within 1 of $k/n$. What does is the
moments of the ``charge'' density $\rho_i(k)=\mathbf{1}[\sigma(k)=i]-1/n$.

We say that a block of $B$ consecutive picks has \emph{multipole order} $a$ if its
moments $\mu_{s,i}=\sum_{t<B}t^s\rho_i(t)$ vanish for $s<a$ and every player. Then,
for an order made of aligned blocks of $B$ picks with $B\mid M$ and
$f\in C^{a+1}([0,1])$, expanding $f$ to order $a$ inside each block as in the proof
of Proposition~\ref{prop:lattice} gives
\begin{equation}\label{eq:multipole}
G_i=\gamma+\frac{1}{a!\,M^a}\sum_c f^{(a)}\!\left(\tfrac{cB}{M}\right)\mu_{a,i}(c)+O(M^{-a}),
\end{equation}
with $\mu_{a,i}(c)$ the $a$-th moment of block $c$. Two cases follow.
\begin{itemize}
\item \emph{Repeated blocks}, $\mu_{a,i}(c)=\mu_{a,i}$: the sum is a Riemann sum,
$\simeq\mu_{a,i}[f^{(a-1)}(1)-f^{(a-1)}(0)]\,M^{1-a}/(a!\,B)$, a bulk term, and
$\Spread\sim M^{-a}$. The fixed cycle has $a=1$ ($B=n$); the rotating order
($B=n^2$) and the snake ($B=2n$) have $a=2$, which is the origin of the bulk terms
of Eqs.~\eqref{eq:cyclic}--\eqref{eq:snake}.
\item \emph{Random blocks}, independent with $\mathbb E\,\mu_{a,i}(c)$ the same for
every player: the sum is a random walk of $M/B$ steps, and $\Spread\sim M^{-(a+1/2)}$.
Random rounds are random dipoles ($a=1$, $M^{-3/2}$, the exponent measured in Table~\ref{tab:exponents});
a random permutation per pair of rounds, reversed in the second, gives random
quadrupoles ($a=2$, $M^{-5/2}$); a sequence of aligned Prouhet blocks of $n^L$
picks, each with its labels shifted by a random amount, has $a=L$ and gives
$M^{-(L+1/2)}$. The measured exponents agree with $-(a+\tfrac12)$ to within $0.03$
for $a=1,2,3$ and $n=2,3$.
\end{itemize}
The Prouhet order is the limit of this hierarchy: its aligned blocks of $n^L$ picks
have multipole order $L$ for every $L$, so no bulk term survives at any order
(Theorem~\ref{thm:remainder}). In the language of generating functions, the
class sums of all polynomials of degree $<a$ are equal on a block if and only if,
for $m=1,\dots,n-1$, $\sum_{t<B}e^{2\pi i m\sigma(t)/n}z^t$ has a zero of order $a$ at
$z=1$. For the Prouhet block,
\begin{equation}\label{eq:genfun}
\sum_{t<n^L}e^{2\pi i m\,\dsum(t)/n}z^t=\prod_{j=0}^{L-1}\ \sum_{d=0}^{n-1}
\bigl(e^{2\pi i m/n}z^{n^j}\bigr)^d,
\end{equation}
and every factor vanishes at $z=1$, which is Prouhet's theorem in three lines. The
same structure appears in periodically and randomly driven quantum many-body
systems. There, random sequences of $n$-th order multipoles of two unitaries,
built recursively as Thue--Morse blocks, have a Fourier transform that vanishes
as the $n$-th power of the frequency and a prethermal lifetime that grows as
$T^{-(2n+1)}$ with the driving period $T$; the Thue--Morse drive is the limit
$n\to\infty$, with a heating time that grows faster than any power of the
driving frequency, as $(\omega/g)^{C\ln(\omega/g)}$ with $g$ a typical energy
scale~\cite{zhao2021random,mori2021rigorous}.
In the turn orders above, random multipoles of order $a$ give
$\Spread\sim M^{-(a+1/2)}$, and the Prouhet order, the $\mathbb Z_n$ Thue--Morse
sequence, removes the bulk at every order. What the two settings share is this
structure: a generating function that is a product of factors vanishing at
$z=1$, Eq.~\eqref{eq:genfun}, and exponents counted by the multipole order. What
they do not share is the physics: a turn order has no dynamics and no
noncommuting operators, and no result passes from one setting to the other; the
parallel only organizes the exponents. The behind-first
rule reaches the same end by feedback rather than by construction: its pairs of
rounds are snake quadrupoles whose orientation is set by the current gains, so
that their moments do not accumulate (Proposition~\ref{prop:pairs}).

\section{Numerical results}\label{sec:results}

\subsection{Deterministic profiles}\label{sec:det}
Figures~\ref{fig:sequences}--\ref{fig:scaling} illustrate the orders, the
trajectories of the gains, the exact cancellation and the scaling of the worst
case. Table~\ref{tab:exponents} collects the fitted exponents of the worst-case
spread $\Spread^\ast(M)$ over windows of game lengths $(M/2,M]$ for $n=3$, in the
consumed convention with $R\le4096$ rounds for the polynomial profiles, computed
exactly, $R\le2048$ for the others and $R\le1024$ for the behind-first rule,
next to the predictions of Sec.~\ref{sec:theory}. Every exponent agrees with its
prediction to within $0.12$, apart from the cases below, which
Sec.~\ref{sec:theory} explains. Logarithmic laws (the fixed cycle on exponential order statistics,
every order on $1/k$) show their local slopes, $-0.87$ for $\ln M/M$ and $-0.13$ for
$1/\ln M$. The balanced orders on $e^{-5\sqrt x}$ fall slightly short of $-3/2$,
because of the $M^{-1/2}$ corrections of Eq.~\eqref{eq:lattice}. The behind-first
rule on $e^{-5\sqrt x}$ is measured within its catch-up transient
(Sec.~\ref{sec:adaptive}).

\begin{table*}[t]
\caption{Exponents of the worst-case spread $\Spread^\ast(M)$, $n=3$, consumed
convention: measured slope (prediction of Sec.~\ref{sec:theory}). ``ln'' marks a
logarithmic law, $\ln M/M$ or $1/\ln M$, whose local slope is shown; ``tr'' marks
a slope measured within a transient, here the catch-up phase of the behind-first
rule, whose asymptote is given. Fits over the last four windows, up to
$R=4096$ rounds for the polynomial profiles (exact arithmetic), $R=2048$ for the
others and $R=1024$ for the behind-first rule.}
\label{tab:exponents}
\begin{ruledtabular}
\begin{tabular}{lcccccc}
profile & fixed & rotating & snake & Prouhet & random & behind-first \\
\hline
$e^{-5x}$ & $-1.00$ ($-$1) & $-1.99$ ($-$2) & $-1.99$ ($-$2) & $-2.10$ ($-$2) & $-1.44$ ($-$3/2) & $-1.98$ ($-$2) \\
$(1-x)^2$ & $-1.00$ ($-$1) & $-2.00$ ($-$2) & $-2.00$ ($-$2) & $-2.96$ ($-$3) & $-1.54$ ($-$3/2) & $-2.96$ ($-$3) \\
$(1-x)^3$ & $-1.00$ ($-$1) & $-2.00$ ($-$2) & $-2.00$ ($-$2) & $-4.00$ ($-$4) & $-1.52$ ($-$3/2) & $-3.97$ ($-$4) \\
$e^{-5\sqrt{x}}$ & $-1.02$ ($-$1) & $-1.45$ ($-$3/2) & $-1.45$ ($-$3/2) & $-1.48$ ($-$3/2) & $-1.38$ ($-$3/2) & $-4.60$ ($-$2\,tr) \\
exp.\ order stat. & $-0.87$ (ln) & $-1.00$ ($-$1) & $-1.00$ ($-$1) & $-1.00$ ($-$1) & $-0.99$ ($-$1) & $-1.94$ ($-$2) \\
$(k+1)^{-1}$ & $-0.13$ (ln) & $-0.13$ (ln) & $-0.13$ (ln) & $-0.13$ (ln) & $-0.13$ (ln) & $-0.15$ (ln) \\
\end{tabular}
\end{ruledtabular}
\end{table*}

The same agreement holds for $n=2$ (largest deviation $0.09$). For $n\ge4$ two
cases are still pre-asymptotic at these game lengths: the Prouhet order on
$e^{-5x}$, which shows a slope close to $-3$ instead of $-2$ because $f'(1)=-5e^{-5}$
is small and the crossover length of Remark~\ref{rem:remainder} is large, and,
for $n=9,10$, the behind-first rule on exponential order statistics. All other
exponents for $n\le10$ are within $0.31$ of their predictions. The prefactors of
the fixed, rotating, snake and Prouhet orders agree with the leading-order
formulas of Sec.~\ref{sec:others} to within $5\times10^{-4}$ for the fixed,
rotating and snake orders and $6\times10^{-3}$ for the Prouhet order at
$R\in(2048,4096]$, with the same pre-asymptotic exception (the Prouhet order on
$e^{-5x}$ for $n\ge7$).

\subsection{Profile classification}\label{sec:phase}
\begin{figure*}[t]
  \centering
  \includegraphics[width=\textwidth]{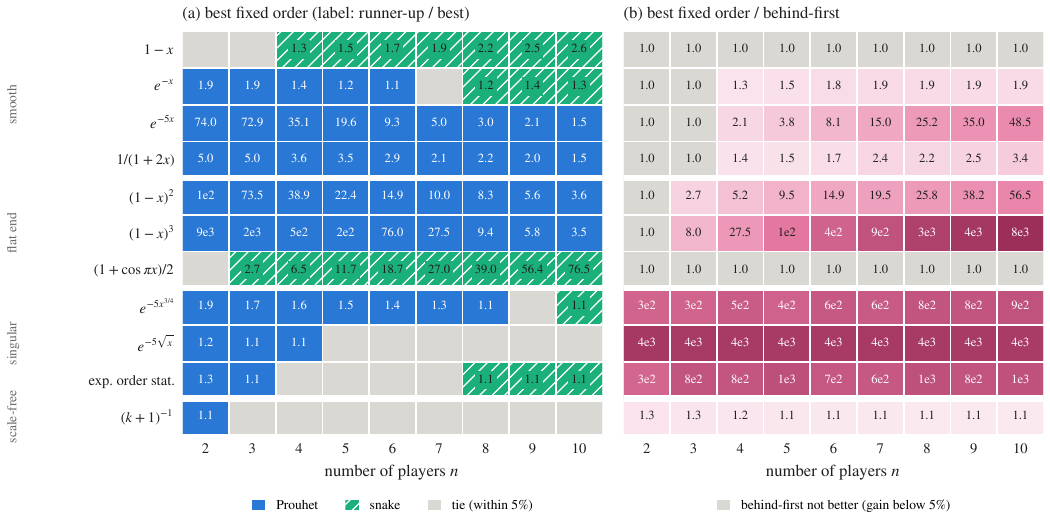}
  \caption{Best turn order by value profile and number of players, from the
  worst-case spread over $R\in(256,512]$ rounds, consumed convention. (a) Best of
  the rotating, snake and Prouhet orders; the label is the factor by which the
  runner-up is worse ($9\mathrm{e}3$ means $9\times10^3$), and gray marks a tie within 5\%.
  The rotating order is never strictly best. (b) Factor by which the behind-first
  rule beats the best fixed order; gray where it gains less than 5\%.}
  \label{fig:phase}
\end{figure*}

Figure~\ref{fig:phase} summarizes which order is best for eleven profiles,
grouped by the regimes of Sec.~\ref{sec:theory}, and $n=2$ to $10$, using the
worst-case spread over $R\in(256,512]$. Five patterns follow from the theory.
(i) The rotating order is never strictly best: in every cell the Prouhet order
or the snake is at least as good. (ii) For smooth profiles with $f'(1)\ne0$ the
choice between the Prouhet order and the snake is set by Eqs.~\eqref{eq:prouhet_nu1}
and~\eqref{eq:snake}, whose worst cases differ by the factor
$2\lfloor n^2/4\rfloor|f'(1)|/[(n-1)|f'(0)+f'(1)|]$: the Prouhet order wins by a
factor that grows with the steepness of the profile (74 for $e^{-5x}$ at $n=2$) and
falls with $n$, and the snake takes over where the factor crosses 1: for linear
values from $n=4$ and for $e^{-x}$ from $n=7$ (a tie within 5\% in
Fig.~\ref{fig:phase}, a clear lead from $n=8$). (iii) When the values flatten at
the end the Prouhet order wins by orders of magnitude ($9\times10^3$ for
$(1-x)^3$ at $n=2$), because its exponent increases and the others' does not.
(iv) For the cosine profile, flat at both ends, the snake wins
(Sec.~\ref{sec:others}): the runner-up, the rotating order, is worse by a factor
that grows with $n$, from $2.7$ at $n=3$ to $76.5$ at $n=10$, and the Prouhet order by
11 to 860. (v) For profiles singular at the first
pick the balanced orders share the exponent and differ only through
$K_\sigma$: the factors are at most 1.9, and 11 of the 27 cells are ties; for
$1/k$ every cell but $n=2$ is a tie.
Panel (b) compares the behind-first rule with the best fixed order. It gains
nothing for linear values and for the cosine profile, where the snake is already
as good, and nothing for smooth profiles at $n\le3$, where its law~\eqref{eq:bf_law}
coincides with that of the Prouhet order. Its gain grows with $n$ for smooth and
flat-end profiles, reaches $3\times10^2$ to $4\times10^3$ for the singular profiles,
where it replaces $M^{-(1+\beta)}$ by $M^{-2}$, and is only 6 to 30\% for $1/k$, where the round
bound of Proposition~\ref{prop:round_bound} holds for every order.
Measured curves, the fantasy points of eleven NFL seasons, behave as the singular
profiles do: the balanced orders are close and the behind-first rule is better by
a large factor (Sec.~\ref{sec:fixedpool}, Table~\ref{tab:real}).

\subsection{Random values}\label{sec:random}
When the values of Game~1 are the order statistics of $M$ fresh i.i.d.\ draws in
every game, the spread has two sources: the order's own bias and the randomness
of the values. We played every order for $n=2,3,4,5,7,10$, $R=2^j$ and $3\cdot2^j$
up to $R=4096$, and six distributions (uniform, normal, exponential, log-normal,
Pareto with $\alpha=3$ and $\alpha=1.5$), with $4\times10^6$ games per case
($2\times10^5$ for the longest games). Since the gains are linear in the values,
the mean gains are those of the mean profile, the expected order statistics, so
the \emph{systematic} spread $\Spread_{\rm sys}$, the spread of the mean gains, is
the deterministic spread of Secs.~\ref{sec:theory} and~\ref{sec:heavy}. The
fluctuations are measured by $\sigma=n\,[\frac1n\sum_i\mathrm{Var}\,g_i]^{1/2}$, the
typical spread that the randomness of the values alone produces.

\begin{table}[t]
\caption{Random values, $n=3$, $R=2^j$: fitted exponents of the systematic spread
of the Prouhet order and of the fixed cycle, with the prediction of
Sec.~\ref{sec:heavy} for the balanced orders, the exponent of the fluctuation
scale $\sigma$, and the ratio $\Spread_{\rm sys}/\sigma$ for the Prouhet order at the
largest game, $M=12288$. Fits over the five largest games.}
\label{tab:random}
\begin{ruledtabular}
\begin{tabular}{lccccc}
\hline\hline
 & \multicolumn{2}{c}{Prouhet, systematic} & cycle & fluct. & \\
values & pred. & fit & fit & $\sigma$ & ratio \\
\hline
uniform & $-2$ & $-2.00$ & $-1.00$ & $-1.50$ & $0.048$ \\
normal &  & $-0.95$ & $-0.93$ & $-1.07$ & $3.5$ \\
exponential & $-1$ & $-1.00$ & $-0.89$ & $-1.00$ & $1.9$ \\
log-normal &  & $-0.81$ & $-0.75$ & $-0.80$ & $1.8$ \\
Pareto, $\alpha=3$ & $-2/3$ & $-0.67$ & $-0.65$ & $-0.64$ & $1.3$ \\
Pareto, $\alpha=1.5$ & $-1/3$ & $-0.33$ & $-0.33$ & $-0.20$ & $1.3$ \\
\hline\hline
\end{tabular}
\end{ruledtabular}
\end{table}

The systematic spread follows the predictions (Table~\ref{tab:random}): $M^{-2}$ for
uniform values, which are linear, $M^{-1}$ for exponential order statistics,
$M^{-2/3}$ and $M^{-1/3}$ for the two Pareto laws, and close to $\ln M/M$ for the
fixed cycle on exponential values. The fitted exponents of the balanced orders
agree with the predictions to within $0.11$ for every odd $n$; for even $n$ the
lengths $R=2^j$ are multiples of $n$, and the Prouhet bias on uniform values falls
below the statistical error of the mean gains. The snake has no systematic
spread at all for the uniform and normal laws: for even $R$ it is a palindrome,
$\sigma_\snk(M-1-k)=\sigma_\snk(k)$, so every player's picks pair up symmetrically
about the middle of the game, and a profile with $v_k+v_{M-1-k}$ constant, as for
the expected order statistics of any symmetric law, is shared exactly.

\begin{figure*}[t]
  \centering
  \includegraphics[width=\textwidth]{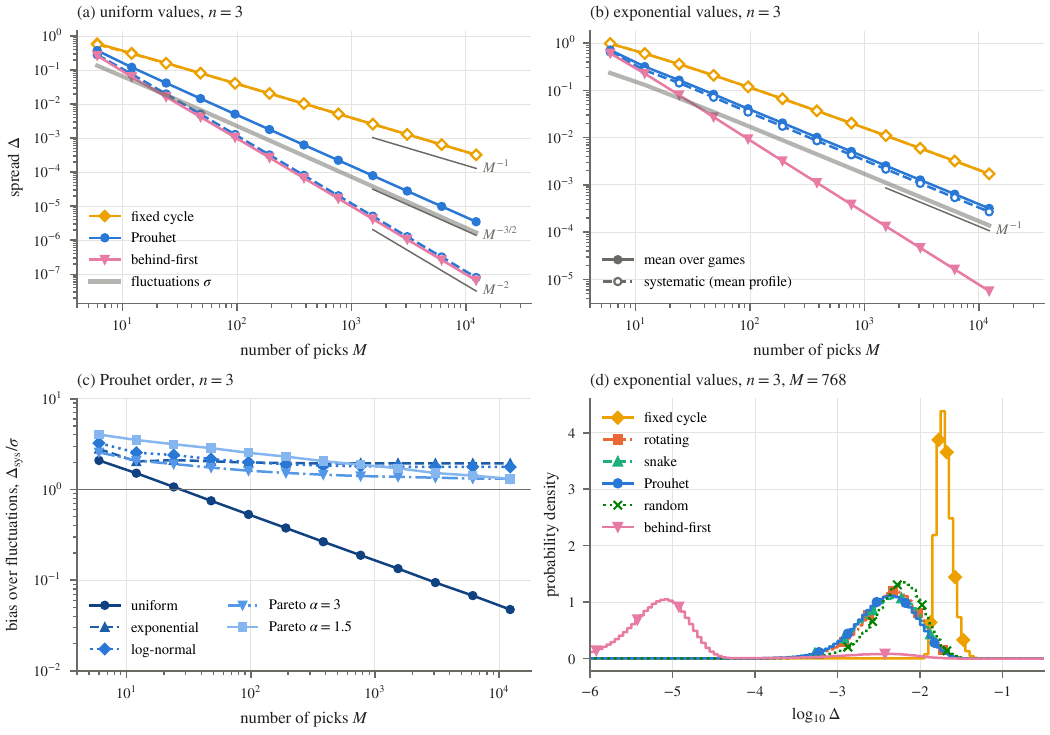}
  \caption{Game~1 with random values, $n=3$, $R=2^j$ rounds. (a) Uniform values:
  mean spread over games (filled) and systematic spread of the mean profile
  (open, dashed) for the fixed cycle, the Prouhet order and the behind-first
  rule, with the fluctuation scale $\sigma$ (gray). (b) The same for
  exponential values. (c) Systematic spread over $\sigma$ for the Prouhet order.
  (d) Distribution of $\log_{10}\Spread$ over games, exponential values,
  $M=768$.}
  \label{fig:random}
\end{figure*}

How the bias compares with the fluctuations depends on the distribution
(Fig.~\ref{fig:random}). For bounded values the fluctuations decay as $M^{-3/2}$,
more slowly than the bias of the balanced orders, $M^{-2}$, which falls below
$\sigma$ after 16 rounds for $n=3$, 64 for $n=5$ and $7$ and 512 for $n=10$; beyond
that, the mean spread of every balanced order is set by the fluctuations, and
the choice among them is lost in the noise of a single game. These are the first
$R=2^j$ with $\Spread_{\rm sys}<\sigma$, so they are resolved to a factor of 2; the
two fitted power laws cross at $R\approx9$, 25, 100 and 250. For $n=4$ every
$R=2^j\ge4$ is a multiple of $n$, and the bias is below $\sigma$ from $R=4$ on. The fixed cycle
never reaches this regime: its bias, $M^{-1}$, stays 150 to 550 times $\sigma$ at the
longest games. For values that scale with the game, exponential, log-normal and
Pareto with $\alpha=3$, the fluctuations decay with the same power of $M$ as the bias,
so their ratio tends to a constant: for $n=3$ it levels off at 1.3 to 1.9
(Fig.~\ref{fig:random}c and Table~\ref{tab:random}), and at the longest games it
goes from about 1 at $n=2$ to 3 to 6 at $n=10$. There is no crossover, and the order matters at every
length, the more so the more players there are. For Pareto values with
$\alpha=1.5$ the fluctuations decay more slowly, as $M^{-0.2}$, and for $n=3$ the
bias would fall below them only after about $10^5$ picks.

The behind-first rule sees the realized values, and so corrects the fluctuations
as well as the bias. For uniform values its mean spread decays as $M^{-2}$ for
every $n$, below the fluctuations of every fixed order. For exponential values its
spread has two modes (Fig.~\ref{fig:random}d). In most games the rule reaches its
end-of-game law, and the median spread decays as $M^{-2}$ (fitted slopes $-2.03$ to
$-2.06$ over the five longest games, $n=2$ to $10$); in
a fraction of games it stays at the level of the balanced orders, $M^{-1}$, and
that fraction decays as $M^{-0.50}$ (from 14 to 38\% at $R=64$ to 1.6 to 5.1\% at
$R=4096$), so that the mean decays as $M^{-3/2}$. For the Pareto laws the rule gains
nothing, as the round bound of Proposition~\ref{prop:round_bound} requires.

The upper mode is made of the games in which the player who takes the first pick
is never overtaken. In them the catch-up phase of Sec.~\ref{sec:adaptive} never
ends, as in the round bound, and the game ends with a lead of the order of the
first spacing $v_0-v_1$, so that the spread stays at order $M^{-1}$. In up to 20000
games (at least 4882) for each $n$ and $R$ the two sets nearly coincide: almost every game in the upper
mode is never overtaken (95 to 100\% at $R\ge1024$), a few never-overtaken games
end with a lead below the threshold (3 to 22\%), and the two classifications agree
in 98.6 to 99.9\% of the games at $R=4096$. The median top spacing $v_0-v_1$ is 3.6
to 4.9 in the upper mode and 0.65 to 0.67 in the lower one. For two players the
probability is exact.
\begin{proposition}[Lead kept, $n=2$]\label{prop:lead_kept}
Let the $M=2R$ values be the order statistics of independent exponential
variables of unit mean, and let two players follow the behind-first rule. The
probability that the player who picks first is ahead after every round is
\begin{equation}\label{eq:lead_kept}
P_R=\prod_{r=1}^{R-1}\frac{2r+1}{2r+2}=\frac{2}{4^R}\binom{2R}{R}
\simeq\frac{2}{\sqrt{\pi R}}.
\end{equation}
\end{proposition}
\begin{proof}
By R\'enyi's representation the spacings $v_k-v_{k+1}=E_k/(k+1)$ are independent,
with $E_k$ exponential of unit mean. After round 0 the first picker leads by $E_0$.
While that player leads, the other picks first, and round $r\ge1$ lowers the lead
by $v_{2r}-v_{2r+1}=E_{2r}/(2r+1)$. The lead only decreases, so it stays positive
to the end exactly when $E_0>S=\sum_{r=1}^{R-1}E_{2r}/(2r+1)$. Since $E_0$ is
independent of $S$, $P_R=\mathbb E\,e^{-S}=\prod_{r=1}^{R-1}[1+1/(2r+1)]^{-1}$.
\end{proof}
The lead is of order one, with an exponential tail, while the capacity to catch
up, $\sum_rE_{2r}/(2r+1)$, grows only like $\tfrac12\ln R$; hence the slow decay.
Equation~\eqref{eq:lead_kept} gives 0.141, 0.0705, 0.0353 and 0.0176 at $R=64$,
256, 1024 and 4096, against measured never-overtaken fractions of 0.140, 0.072,
0.035 and 0.018: it is the measured $M^{-1/2}$ of the upper mode, with its
prefactor. For $n\ge3$ the closest chaser changes from round to round and we have
no formula; the never-overtaken fraction decays as $M^{-0.46}$ to $M^{-0.51}$
($n=3,5,10$, $R\ge256$).

\subsection{Per-round drafts}\label{sec:draft}
In Game 2 every round reveals $n$ fresh i.i.d.\ items, and the players take them
greedily in the round's order, so the player in position $p$ receives the $p$-th
largest of $n$ draws, with mean $\mu_p$. The rounds are independent and identically
distributed, so the trends that drive Sec.~\ref{sec:theory} are absent.

\begin{proposition}[Position counts]\label{prop:draft}
In Game 2 the joint distribution of the gains depends only on the multiset of
the permutations played in the $R$ rounds, and the distribution of one player's
gain only on how often the player sits in each position. Hence, when $n\mid R$, the
rotating and Prouhet orders make the gains exchangeable under cyclic relabelling
of the players: all players have the same distribution of gains and the same
probability of winning. For any $R$ the two orders give the same distribution up
to a relabelling of the players.
\end{proposition}
\begin{proof}
The gains are $\sum_r\pi_r(X_r)$ with $X_r$ the sorted draws of round $r$, i.i.d.\
over $r$, and $\pi_r$ the permutation of round $r$; the order of the terms does not
matter. In both orders every aligned block of $n$ rounds plays each cyclic shift
once (Remark~\ref{rem:practical}), so for $n\mid R$ the multiset is invariant under
cyclic relabelling, which acts transitively on the players. An incomplete final
block of $q$ rounds plays $q$ consecutive cyclic shifts in both orders, starting
from shift $0$ for the rotating order and from $\dsum(c)$ for the Prouhet order,
which is a relabelling.
\end{proof}

\begin{figure*}[t]
  \centering
  \includegraphics[width=\textwidth]{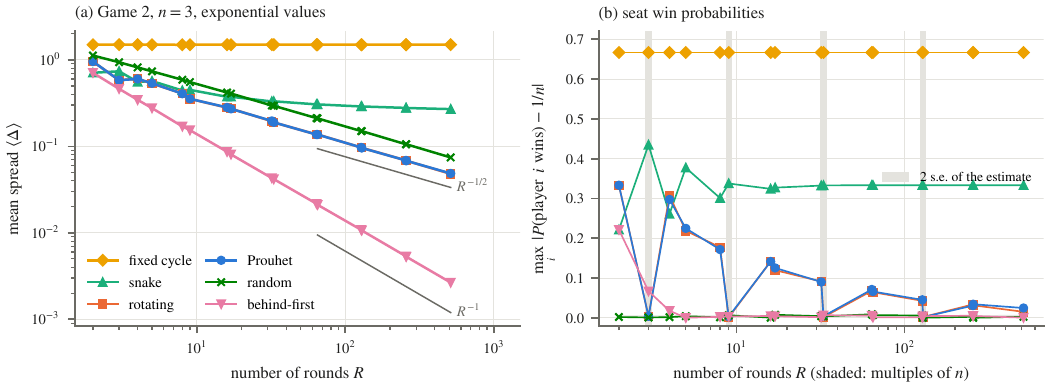}
  \caption{Per-round drafts (Game 2), $n=3$, exponential item values, up to
  $2\times10^4$ games per point. (a) Mean spread against the number of rounds: the fixed cycle
  and the snake keep a bias of order one, the balanced fixed orders fall as
  $R^{-1/2}$ (the rotating and Prouhet curves coincide, as Proposition~\ref{prop:draft}
  requires), and the behind-first rule as $R^{-1}$. (b) Largest deviation of a
  seat's probability of winning from $1/n$. The rotating and Prouhet orders are
  fair only when $R$ is a multiple of $n$ (shaded); random rounds are fair at every $R$,
  and the behind-first rule after a few rounds; the gray band is twice the standard error of the
  estimate.}
  \label{fig:draft}
\end{figure*}

The other fixed orders do not even become fair on average. In the fixed cycle the
first player takes the maximum of every round and wins with probability one, and
$\Spread\to(\mu_1-\mu_n)/\bar\mu$. In the snake order the pair sums
$\mu_p+\mu_{n+1-p}$ differ unless the distribution is symmetric about its mean,
and $\Spread\to\operatorname{range}_p(\mu_p+\mu_{n+1-p})/(2\bar\mu)$: zero for uniform or
normal values, but $0.15$ to $0.93$ for exponential and Pareto values at $n=3,5$.
For the balanced orders only the fluctuations remain, and with finite variance
$\Spread\sim R^{-1/2}$ for rotating, Prouhet and random rounds alike. The behind-first
rule does better than the four fixed orders and random rounds: by Lemma~\ref{lem:contraction} its range
of gains never exceeds the largest within-round spread seen so far, and the
mean spread falls as $R^{-1}$ (measured slopes $-1.00$ for uniform and exponential
values, $-0.97$ for Pareto(3)). Its seat win rates become fair within a few rounds (for $n=3$ to 5 they are off
by up to $0.28$ at $R=2$ and $0.13$ at $R=3$ to 7, and by at most $0.02$ from $R=8$
on), while
those of the rotating and Prouhet orders are fair only when $n\mid R$ and are
off by up to $0.78$ otherwise, and still by $0.04$ to $0.33$ at $R=16$ to 33. For Pareto(1.5) values, with infinite
variance, all the exponents are smaller ($-0.25$ for the balanced orders, $-0.45$
for behind-first at $R\le512$). The limits of the fixed cycle and the snake agree
with the formulas to four digits for every distribution.
Figure~\ref{fig:draft} shows both effects for $n=3$ and exponential values.

\subsection{Optimal sequences}\label{sec:optimal}
\begin{figure*}[t]
  \centering
  \includegraphics[width=\textwidth]{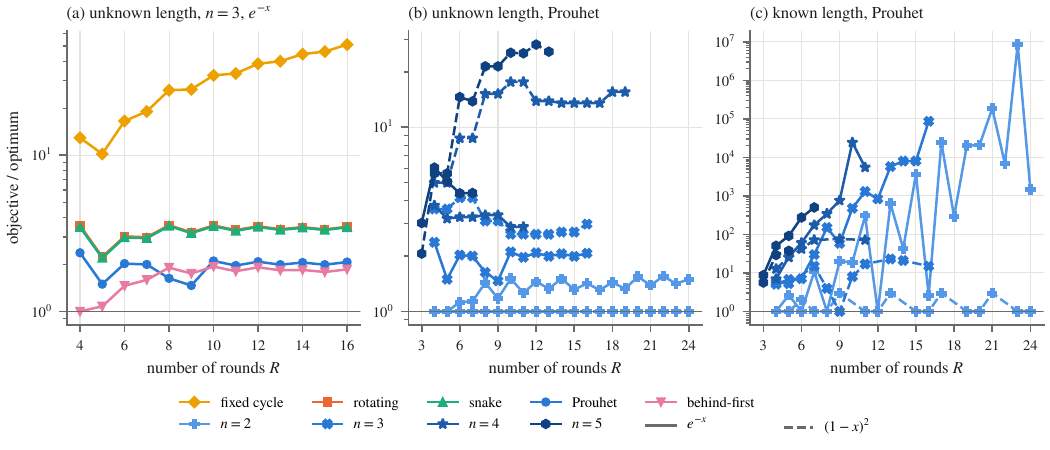}
  \caption{Distance to the exact optimum among round-based orders: objective of
  each order over the optimum, against the number of rounds. (a) Unknown game
  length (scaled objective), $n=3$, $f(x)=e^{-x}$, every order. (b) The same
  objective, Prouhet order, $n=2$ to $5$ (darker for larger $n$); solid $e^{-x}$,
  dashed $(1-x)^2$. (c) Known game length (spread of the full game), as in (b);
  where the optimum is exactly fair and the Prouhet order is not, the point is
  left out.}
  \label{fig:optimal}
\end{figure*}

How far are the standard orders from the best possible one? We searched exactly,
by branch and bound, all round-based orders (one permutation of the $n$ players
per round, the first round fixed by relabelling the players) for $n=2$ to $5$ and
up to $R=24$, 16, 11 and 7 rounds, respectively, with the profiles $e^{-x}$ and
$(1-x)^2$ in the consumed convention; for $(1-x)^2$ and an unknown game length the
search goes on to $R=19$ for $n=4$ and $R=13$ for $n=5$. Every order of
Sec.~\ref{sec:orders} is round-based, and so is the behind-first rule for
deterministic values, so all of them lie in the search space. A search over all
sequences of two players, not only round-based ones, with independent Borda
preferences, finds that the fairest ones are usually not the Thue--Morse
order~\cite{keith2019fair}; here the values are common, the orders round-based,
and $n$ goes up to 5. Two objectives
were minimized. For a known game length it is the spread of the full game,
$\Spread(M)$. For an unknown length it is
$\max_{R/2<R'\le R}(R'/R)^2\,\Spread(nR')$, the worst stopping time after the
middle of the game, with the weight putting all stopping times on the common
$M^{-2}$ scale of the balanced orders. (The unweighted $\Spread^\ast$ is set by the
shortest game in the window and has many tied optima; its ratios are similar.)
Figure~\ref{fig:optimal} shows each order's objective over the optimum.

\paragraph*{Unknown game length.} For two players the Prouhet order is the
optimal round-based order for $(1-x)^2$ at every length searched ($R=4$ to 24),
and within a factor 1.55 of the optimum for $e^{-x}$; the behind-first rule
coincides with it, as Sec.~\ref{sec:adaptive} proved. For $n\ge3$ the Prouhet
order is never optimal. With $e^{-x}$ it is within a factor 1.5
to 2.4 of the optimum for $n=3$, 2.9 to 3.8 for $n=4$ and 3.0 to 6.0 for $n=5$,
with no sign of growth over the lengths searched
[Fig.~\ref{fig:optimal}(a,b)]. For $(1-x)^2$ the factor is 2.6 to 4.1 for
$n=3$. For $n=4$ it grows from 5.0 at $R=4$ to 18 at $R=10$ and 11, and then stays
between 13.6 and 15.6 up to $R=19$, where the snake is worse (17 to 23). For $n=5$ it
is 21 to 28 from $R=8$ to 13, and the snake does better (15 to 21). The fixed
cycle is 3 to 435 times worse than the optimum, and the factor grows with $R$,
since its spread decays only as $M^{-1}$. The behind-first rule is the closest to
the optimum: within a factor 2.0 for $e^{-x}$ and 3.6 for $(1-x)^2$, optimal in
several cases, and at least as fair as the Prouhet order in 64 of the 66 cases
with $n\ge3$. In the games searched, a fixed order designed for one profile and one
range of lengths thus gains a factor of 1.5 to 6 over the Prouhet order for three
to five players with $e^{-x}$, and up to 28 with $(1-x)^2$. For $e^{-x}$ the factor
shows no trend with the length. For $(1-x)^2$ and four players it stays
below its peak at $R=10$ and 11 in all the longer games searched; for five players (14, 21, 25, 28 and 26 at $R=7$, 9, 11, 12 and 13) the
search is too short to show whether it levels off. Whether the factor stays bounded
in longer games remains open in both cases.

\paragraph*{Known game length.} When the length is known in advance the picture
changes completely: an order tailored to it is far fairer than any standard
order, and the gap grows with the length [Fig.~\ref{fig:optimal}(c)]. For
$e^{-x}$ the optimum is unique in every case, and the Prouhet order is $8.6\times
10^4$ times less fair at $n=3$, $R=16$, and $5.5\times10^3$ times at $n=4$,
$R=11$; the behind-first rule, $4\times10^3$ and $8\times10^3$ times. For two
players the Prouhet order is optimal at $R=4$, 6, 8 and 12 but not beyond. For
$(1-x)^2$, whose values are integers up to a common factor, the search finds
exactly fair games: for $n=2$ at $R=4$ and every even $R\ge8$ (the Prouhet order
only when $4\mid R$), for $n=3$ at $R=6$, 9, 12 and 15 (lengths that are multiples of
9, as Theorem 5.4 of Ref.~\cite{bolker2016prouhet} allows), for $n=4$ at $R=8$ and
10, and for $n=5$ at $R=6$ and 7. A tailored order is a good choice only when the
game cannot stop early, since its advantage rests on cancellations at a single
length; for an unknown length the gain is the modest factor above.

\paragraph*{Shortest exactly fair two-player orders.} Exact fairness of a
two-player order of length $m$ for every polynomial profile of degree at most $r$
means that the imbalances $I_\ell(m)$ vanish for $\ell\le r$: the order is an
$r$-regular word in the sense of Ref.~\cite{bolker2016prouhet}, an element of
$\mathrm{PTE}(m,2,r)$, or equivalently a polynomial with coefficients $\pm1$ and
length $m$ divisible by $(x-1)^{r+1}$ (a Littlewood polynomial of order $r+1$).
Bolker et al.\ conjectured (their Conjecture 5.3) that, for $r\ge2$, binary
$r$-regular words exist if and only if $m=k\,2^r$ with $k\ge2$, and that the
Thue--Morse prefix is the only one of length $2^{r+1}$. Both parts were in fact
already contradicted by earlier work on Byrnes' problem for Littlewood
polynomials: Boyd showed that the shortest polynomial of order 6 has length 48,
not 64, and found three symmetric ones of length 64, Thue--Morse among
them~\cite{boyd1997problem}, which are all there are~\cite{buhler2021littlewood};
the sets of admissible lengths, $16+8\N$ for order 4, $32+8\N$ for order 5 and
$\{48\}\cup(64+8\N)$ for order 6, follow from his results as completed by Berend
and Golan~\cite{berend2006littlewood}, and were extended to order 9 by Buhler et
al.~\cite{buhler2021littlewood}. Our exhaustive counts for $r=3$, 4 and 5 and
every even length up to 64 (leaving out the multiples of $2^r$ above
$2^{r+1}$, where existence is proved), with code that reproduces the counts
$|\mathrm{PTE}(18,3,2)|=9$ and $|\mathrm{PTE}(36,3,3)|=152$ of Bolker et al.,
agree with these results (Table~\ref{tab:pte}): 4-regular words exist at lengths
32, 40 and 56, a 5-regular word at length 48, and $\mathrm{PTE}(64,2,5)$ holds
three words, the Thue--Morse prefix among them. For turn orders this means that
the word of length 48 is a two-player order, not round-based, that is exactly fair
for every polynomial profile of degree up to 5 with 25\% fewer picks than the
Thue--Morse order. Thue--Morse is thus not the shortest order with a given order
of cancellation; what sets it apart is that its prefixes reach every order of
cancellation within one sequence.

\begin{table*}[t]
\caption{Exhaustive counts of binary $r$-regular words, $\mathrm{PTE}(m,2,r)$,
counted up to exchange of the two letters. The last column gives the lengths
allowed by Conjecture 5.3 of Ref.~\cite{bolker2016prouhet}; the lengths found
agree with the known sets of lengths of Littlewood polynomials of order
$r+1$~\cite{boyd1997problem,boyd2002problem,berend2006littlewood}. Multiples of
$2^r$ above $2^{r+1}$ were not searched. Below, one word for each length outside
the conjecture, and the two words of length 64 other than the Thue--Morse
prefix.}
\label{tab:pte}
\centering\small
\setlength{\tabcolsep}{3pt}
\begin{tabular}{rlll}
\hline\hline
$r$ & lengths searched & words found (number) & conjecture \\
\hline
3 & even, 8 to 30 & 16 (1) & 16, 24, 32, \dots \\
4 & even, 16 to 62 & 32 (1), 40 (1), 56 (217) & 32, 48, 64, \dots \\
5 & even, 32 to 64 & 48 (1), 64 (3) & 64, 96, 128, \dots \\
\hline\hline
\end{tabular}

\vspace{2mm}

\begin{tabular}{rrl}
\hline
$r$ & $m$ & word \\
\hline
4 & 40 & \texttt{0011111000010011011010010011011110000011} \\
4 & 56 & \texttt{00011111101001100001001100001111001101111001101000000111} \\
5 & 48 & \texttt{001111011000001001110011110011100100000110111100} \\
5 & 64 & \texttt{0011110010110100000110110110110000110110110110000010110100111100} \\
5 & 64 & \texttt{0110101010010010110110110110000110000110110110110100100101010110} \\
\hline
\end{tabular}
\end{table*}

\subsection{Positional advantage}\label{sec:real}
\begin{figure*}[t]
  \centering
  \includegraphics[width=\textwidth]{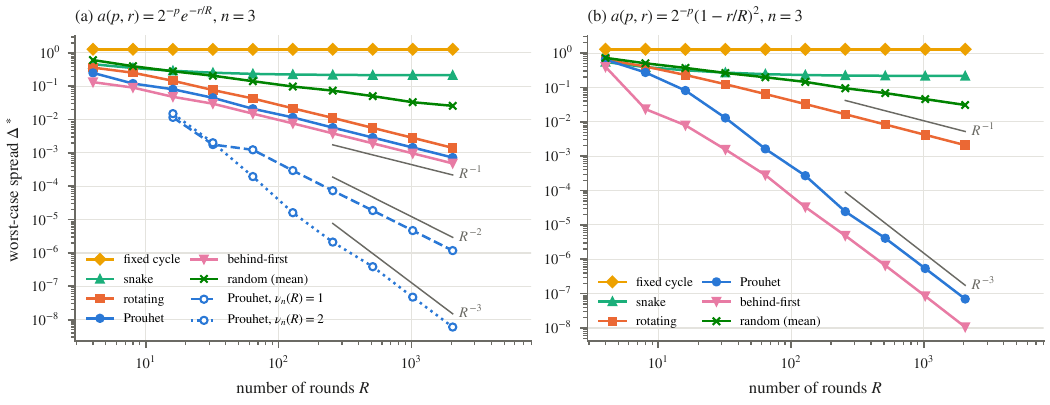}
  \caption{Positional advantage (Game 3) on the decaying seat model
  $a(p,r)=2^{-p}g(r/R)$, $n=3$: worst-case spread over windows of game lengths
  $(R/2,R]$, with random rounds shown as the mean over 200 realizations. (a)
  $g(x)=e^{-x}$. Over all $R$ the Prouhet order falls as $R^{-1}$, like the rotating
  order; restricted to numbers of rounds with base-$n$ valuation $\nu_n(R)=1$ and $2$
  it falls as $R^{-2}$ and $R^{-3}$, the boundary law at the level of rounds. (b)
  $g(x)=(1-x)^2$, an advantage that fades by the end of the game: the Prouhet and
  behind-first orders fall as $R^{-3}$, the rotating order as $R^{-1}$.}
  \label{fig:real}
\end{figure*}

In Game 3 the player in position $p$ (from 0) of round $r$ receives $a(p,r)$. We
use a decaying seat model, $a(p,r)=w_p\,g(r/R)$, with seat weights $w_p=2^{-p}$,
$n-p$ or $\delta_{p0}$ (first seat only) and a time profile $g(x)=1$, $e^{-x}$ or
$(1-x)^2$; fitting $a(p,r)$ to real games is left for future work. Each round of
the rotating and Prouhet orders is a cyclic shift by an offset $t(r)$, with
$t(r)=r$ and $t(r)=\dsum(r)\bmod n$ respectively (Remark~\ref{rem:practical}).
\begin{proposition}[Game 3 as Game 1 one level up]\label{prop:seat}
Let round $r$ of the order be the cyclic shift by $t(r)$, and let
$S_j=\sum_{r<R,\ t(r)=j}g(r/R)$ be the gains of Game 1 played with $R$ picks, order
$t$ and values $g(r/R)$. Then in Game 3 $G_i=\sum_jw_{(i-j)\bmod n}\,S_j$, and
\[
\max_iG_i-\min_iG_i\le\|w-\bar w\|_1\,\bigl(\max_jS_j-\min_jS_j\bigr),
\]
with $\bar w$ the mean seat weight and $\|w-\bar w\|_1=\sum_p|w_p-\bar w|$.
\end{proposition}
\begin{proof}
Player $i$ sits at position $(i-t(r))\bmod n$ of round $r$, which gives the first
formula. For two players $i$ and $k$ the coefficients
$c_j=w_{(i-j)\bmod n}-w_{(k-j)\bmod n}$ add up to zero, so
$G_i-G_k=\sum_jc_j(S_j-m)$ for any $m$; with $m$ the midpoint of the $S_j$,
$|G_i-G_k|\le\tfrac12\sum_j|c_j|\,(\max_jS_j-\min_jS_j)$, and
$\tfrac12\sum_j|c_j|\le\|w-\bar w\|_1$.
\end{proof}
For the Prouhet order $t$ is the Prouhet sequence itself, so the range of the $S_j$
obeys Theorem~\ref{thm:remainder} and Corollary~\ref{cor:boundary} with $R$ in
place of $M$ and $g$ in place of $f$; their proofs do not use $n\mid M$ and hold
with $\nu=\nu_n(R)$, which can now be zero. Since the total is
$R\,\bar g\sum_pw_p+O(1)$, the spread of Game 3 is at most of order
$R^{-(\ell^\ast+1)}$, with $\ell^\ast$ the first $\ell\ge\nu_n(R)$ at which
$g^{(\ell)}(1)\ne0$: the boundary law at the level of rounds, as an upper bound.
The computations show that it is attained. For $g=e^{-x}$ the worst case over $R$
at fixed $\nu=0,1,2$ falls as
$R^{-1}$, $R^{-2}$, $R^{-3}$ (measured slopes $-0.99$ to $-1.01$, $-1.96$ to $-2.04$,
$-2.8$ to $-3.1$ for $n=3,4,5$ and all three seat weights). For $g=(1-x)^2$,
which vanishes at the end with its slope, $\ell^\ast\ge2$ for every $R$; the worst
case over all $R\le2048$ falls as $R^{-2.6}$ to $R^{-2.85}$, and the local slope
reaches $-2.95$ to $-3.00$ by $R=2^{15}$ (seat weights $2^{-p}$, $n=3,4,5$), so the
shortfall is a slow approach to $R^{-3}$. The rotating offsets are periodic,
multipole order 1 at the level of rounds, and give $R^{-1}$ whatever $R$ and $g$. The
fixed cycle and, unless the seat weights are linear, the snake keep a bias of
order one; random rounds give $R^{-1/2}$. The behind-first rule follows the
end-of-game law as well: $R^{-1}$ for $g(1)\ne0$ and $R^{-2.8}$ to $R^{-3.0}$ for
$(1-x)^2$. In Game 1 the rotating and Prouhet orders share the exponent $M^{-2}$
for generic profiles; here, because the seats differ by $O(1)$ within a round and
the rotating offsets are periodic, the Prouhet order wins by a full power of $R$ as
soon as the number of rounds is a multiple of $n$ or the advantage fades by the end
of the game.
Figure~\ref{fig:real} shows the two cases for $n=3$.

\subsection{A long pool stopped early}\label{sec:fixedpool}
In the fixed-pool convention a pool of $L$ items with values $f(k/L)$ is shared
by a game stopped after $t=nR\ll L$ picks. The game then sees only the start of
the profile, where the values are linear, $v_k\simeq f(0)-|f'(0)|k/L$, with
$T\simeq tf(0)$, and the results for linear values carry over with the slope
$|f'(0)|/L$ per pick. The fixed cycle keeps a constant bias,
$\Spread=(n-1)|f'(0)|/(f(0)L)$, whatever $t$; the rotating and Prouhet orders, which
coincide for linear values, have worst case
$\Spread^\ast=n\lfloor n^2/4\rfloor|f'(0)|/(f(0)Lt)$; and the snake and the behind-first
rule, both exactly fair at even $R$, have $\Spread^\ast=n(n-1)|f'(0)|/(f(0)Lt)$. With a long
pool, the snake and behind-first therefore beat the Prouhet order by
$\lfloor n^2/4\rfloor/(n-1)$ for $n\ge4$, the reverse of the ranking of
Sec.~\ref{sec:phase}: the end-of-game structure that the Prouhet order exploits is
never reached. For $L=n\,2^{16}$, $n=3,4,5$ and $e^{-x}$, $e^{-5x}$, $(1-x)^2$, the
measured worst cases over $R\le2048$ agree with these formulas to within 4\%, the
deviation growing like $t/L$ as the game reaches deeper into the profile. A
profile singular at $x=0$ is seen at the scale of single picks, and falls under
Proposition~\ref{prop:lattice} with $T\simeq tf(0)$.

\paragraph*{A real value curve.} A fantasy-football draft is a long pool stopped
early, with a value profile that is measured, not modelled. We take as the value
of pick $k$ the $k$-th largest season total of fantasy points (PPR scoring) among
the quarterbacks, running backs, wide receivers and tight ends of one NFL regular
season (553 to 633 players)~\cite{nflverse2026nflverse}, for each of the eleven
seasons 2015 to 2025, and let $n=8$ to 14 teams draft for $R=12$ to 16 rounds, with
common values and greedy picking, ignoring roster needs: 220 drafts in all. We
take 2025 as the worked example. The curve is steep at the first picks and irregular from one player to the
next, so the classification of Sec.~\ref{sec:phase} places it with the profiles
singular at the start (Sec.~\ref{sec:heavy}): the fixed orders should be close to
one another and the behind-first rule far better. That is what happens
(Table~\ref{tab:real}). In 2025, over $R=12$ to 16 rounds (Table~\ref{tab:real} shows $R=15$), the
fixed cycle leaves a spread of 7.6 to 12.6\% of
a fair share; the rotating, snake and Prouhet orders give 1.1 to 4.2\%, within a
factor of 1.5 of one another, and which of them is best changes with $n$ and $R$
(the snake, the order used in real drafts, for 14 teams); the behind-first rule
gives 0.04 to 0.34\%, 4 to 88 times less than the best of them. The other seasons
tell the same story. In all 220 drafts the fixed cycle is the worst order and the
behind-first rule the best. The balanced orders are within a factor of 1.24 of
one another in the median draft, but more than 1.5 apart in a fifth of the
drafts, up to a factor of 9 where one of them happens to be nearly exact (the
snake, 0.49\%, in 2020); the snake is the best of them in 130 drafts, most often
with 12 teams (45 of 55), and the Prouhet order in 67, mostly for 8 and 10 teams, and
in 15 more it ties for the best with the rotating order, which it equals for $R\le n$.
The Prouhet order is more than 2.6 times less fair than the best balanced order in
13 drafts, 12 of them in 2020. The
behind-first rule leaves a median of 16 times less spread than the best balanced
order. The exception is 2019, where it gains only a factor of 2 to 4 (spread 1.2 to
2.8\%): that season's top player scored 55 points more than the next, and the
team that takes that player is never overtaken, the upper mode of
Sec.~\ref{sec:random} seen in a real curve; with 12 teams its lead falls only from
55 to 42 points in 15 rounds, while in 2025 the first picker's lead of 42 points
is gone after six rounds.

\begin{table*}[t]
\caption{Real drafts: spread of the proportional shares (in \% of a fair share)
after $R=15$ rounds, for $n$ teams drafting by season fantasy points of the NFL
regular seasons~\cite{nflverse2026nflverse}, with common values and greedy
picking: the 2025 season, and the median and range [min, max] over the eleven
seasons 2015 to 2025.}
\label{tab:real}
\begin{ruledtabular}
\begin{tabular}{rlccccc}
\hline\hline
$n$ & season & fixed cycle & rotating & snake & Prouhet & behind-first \\
\hline
8 & 2025 & 7.68 & 1.53 & 1.72 & 1.13 & 0.24 \\
 & 2015--25 & 7.35 [5.92, 9.21] & 2.33 [1.34, 4.28] & 2.22 [1.54, 4.10] & 2.02 [1.13, 3.78] & 0.12 [0.07, 1.42] \\
10 & 2025 & 8.69 & 2.73 & 3.36 & 2.60 & 0.16 \\
 & 2015--25 & 8.72 [8.24, 10.69] & 3.17 [2.44, 5.40] & 2.77 [0.98, 5.36] & 2.76 [2.30, 4.96] & 0.11 [0.05, 1.52] \\
12 & 2025 & 10.85 & 4.22 & 3.63 & 3.82 & 0.16 \\
 & 2015--25 & 10.55 [9.83, 12.96] & 3.73 [3.02, 6.31] & 3.20 [0.49, 5.13] & 3.58 [2.68, 5.92] & 0.16 [0.05, 1.68] \\
14 & 2025 & 12.13 & 3.83 & 3.34 & 3.79 & 0.28 \\
 & 2015--25 & 12.08 [11.08, 14.63] & 4.11 [3.72, 6.56] & 3.34 [1.82, 6.71] & 3.99 [3.72, 6.30] & 0.20 [0.07, 2.00] \\
\hline\hline
\end{tabular}
\end{ruledtabular}
\end{table*}

\subsection{Strategic play}\label{sec:strategic}
So far every player took the most valuable item left. With common values this is
also the strategic choice.
\begin{proposition}[Greedy play with common values]\label{prop:greedy}
In Game~1 with common values and any order fixed in advance, the profile in which
every player always takes the most valuable item left is a subgame-perfect
equilibrium.
\end{proposition}
\begin{proof}
By induction on the number of picks left. Suppose greedy play is a
subgame-perfect equilibrium of every subgame with fewer picks left; then, after
the current pick, the $m$-th of the remaining picks receives the $m$-th largest of
the remaining items. Let the pool be $s_0\ge s_1\ge\dots$ and the mover take
$x=s_j$ instead of $s_0$. The pool left is then $s_0,\dots,s_{j-1},s_{j+1},\dots$
instead of $s_1,s_2,\dots$: item by item in sorted order it is at least as good,
and better in total by exactly $s_0-x$. The mover holds only some of the later
picks and so recovers at most $s_0-x$ of this, and taking $s_0$ is a best reply. By
the one-shot deviation principle of finite games, greedy play is then a
subgame-perfect equilibrium of the whole subgame.
\end{proof}
The argument uses that the order is fixed in advance, so that the later picks of
each player do not depend on the items taken; it does not cover the behind-first
rule. The equilibrium computation below confirms it for the four fixed orders
and $M\le24$: with common values it never departs from greedy play.
With player-specific valuations it is not, since a player may leave an item that
the others do not want and take it later~\cite{kohler1971class,levine2012make}. We
let player $i$ value item $k$ at $u_{ik}=c_k\,e^{\epsilon\xi_{ik}}$, with $c_k=f(k/M)$
the common profile and $\xi_{ik}$ independent standard normal variables, all known
to every player, and measure the spread of the proportional shares,
$n(\max_i-\min_i)\,G_i/\sum_k u_{ik}$, with $G_i$ the value of player $i$'s items to
player $i$. The equilibrium is found exactly by backward induction over the
$2^M$ sets of remaining items, which limits the games to $M\le24$ picks. No
shortcut is expected: for two players the equilibrium is found in linear time,
but for more there can be exponentially many equilibria and computing even one
is PSPACE-hard~\cite{kalinowski2013strategic}. For each
order, 200 draws of the valuations are played both sincerely and in
equilibrium. The behind-first rule is left out: its order depends on the course
of the game, and with it the strategies. In a related model, where each player
reports one ranking before the picks start, every pure Nash equilibrium of a
recursively balanced order is $1/2$-EF1 and proportional up to one item, but not
always EF1~\cite{amanatidis2026revisiting}; such guarantees bound the envy for
each instance, while we measure how much the spread changes on average.

\begin{table*}[t]
\caption{Strategic play, $f(x)=e^{-x}$, the longest game for each $n$ ($M=20$ to
$24$): mean spread of the proportional shares in the subgame-perfect equilibrium,
and in parentheses its ratio to sincere play on the same 200 draws of the
valuations, for noise $\epsilon$ of the player-specific valuations. The last column
is the fraction of draws in which the equilibrium differs from sincere play
under the Prouhet order. For $n=5$ and $R=4<n$ the Prouhet and rotating orders
coincide.}
\label{tab:strategic}
\begin{ruledtabular}
\begin{tabular}{rrrccccc}
\hline\hline
$n$ & $R$ & $\epsilon$ & fixed cycle & rotating & snake & Prouhet & changed \\
\hline
2 & 12 & $0$ & $0.042$ ($1.00$) & $0.002$ ($1.00$) & $0.002$ ($1.00$) & $0.000$ ($1.00$) & $0.00$ \\
2 & 12 & $0.1$ & $0.046$ ($1.07$) & $0.023$ ($1.02$) & $0.023$ ($1.02$) & $0.022$ ($0.99$) & $0.95$ \\
2 & 12 & $0.3$ & $0.068$ ($1.03$) & $0.056$ ($1.05$) & $0.056$ ($1.05$) & $0.055$ ($1.02$) & $0.93$ \\
2 & 12 & $1$ & $0.179$ ($1.27$) & $0.152$ ($1.21$) & $0.152$ ($1.21$) & $0.146$ ($1.14$) & $0.92$ \\
\hline
3 & 8 & $0$ & $0.083$ ($1.00$) & $0.011$ ($1.00$) & $0.005$ ($1.00$) & $0.005$ ($1.00$) & $0.00$ \\
3 & 8 & $0.1$ & $0.092$ ($1.02$) & $0.045$ ($1.00$) & $0.052$ ($1.05$) & $0.047$ ($1.00$) & $0.89$ \\
3 & 8 & $0.3$ & $0.143$ ($1.01$) & $0.111$ ($1.02$) & $0.116$ ($0.98$) & $0.114$ ($1.04$) & $0.99$ \\
3 & 8 & $1$ & $0.422$ ($1.09$) & $0.410$ ($1.09$) & $0.386$ ($1.03$) & $0.394$ ($1.04$) & $0.94$ \\
\hline
4 & 6 & $0$ & $0.125$ ($1.00$) & $0.030$ ($1.00$) & $0.010$ ($1.00$) & $0.018$ ($1.00$) & $0.00$ \\
4 & 6 & $0.1$ & $0.138$ ($1.02$) & $0.065$ ($0.95$) & $0.074$ ($1.05$) & $0.061$ ($0.95$) & $0.94$ \\
4 & 6 & $0.3$ & $0.245$ ($1.01$) & $0.189$ ($0.96$) & $0.188$ ($0.98$) & $0.182$ ($0.97$) & $0.96$ \\
4 & 6 & $1$ & $0.812$ ($1.12$) & $0.740$ ($1.06$) & $0.742$ ($1.05$) & $0.770$ ($1.10$) & $0.98$ \\
\hline
5 & 4 & $0$ & $0.200$ ($1.00$) & $0.059$ ($1.00$) & $0.025$ ($1.00$) & $0.059$ ($1.00$) & $0.00$ \\
5 & 4 & $0.1$ & $0.221$ ($1.00$) & $0.108$ ($1.00$) & $0.104$ ($0.98$) & $0.108$ ($1.00$) & $0.70$ \\
5 & 4 & $0.3$ & $0.355$ ($1.04$) & $0.262$ ($0.95$) & $0.272$ ($1.02$) & $0.262$ ($0.95$) & $0.95$ \\
5 & 4 & $1$ & $1.352$ ($1.10$) & $1.225$ ($1.07$) & $1.256$ ($1.10$) & $1.225$ ($1.07$) & $0.96$ \\
\hline\hline
\end{tabular}
\end{ruledtabular}
\end{table*}

Strategic play changes the outcome in most games once the noise reaches 30\%,
for $e^{-x}$ already at 10\% (Table~\ref{tab:strategic}), but it changes the
spreads little: over all
126 cases with $\epsilon>0$ (both profiles, $n=2$ to $5$, every length), the
equilibrium spread is 0.89 to 1.36 times the sincere one, and the largest
increases are those of the fixed cycle at $\epsilon=1$. The fixed cycle remains the
worst order in all 126 cases. The differences among the balanced orders shrink
as the valuations become more personal. With common values the worst of the
rotating, snake and Prouhet orders has typically twice the spread of the best
(median over the cases with $M\ge12$); at $\epsilon=0.1$ the median difference is
8\%, although the snake keeps a lead of up to 69\% for $(1-x)^2$ and $n=5$; at
$\epsilon=1$ the three are within 7\% of each other in equilibrium (all 42 cases)
and under sincere play in 41 of them (12\% for $(1-x)^2$, $n=2$, $R=11$), inside
twice the statistical error of 200 draws. Player-specific
valuations thus act like the random values of Sec.~\ref{sec:random}: as their
noise grows, it, rather than the order's bias, sets the spread of the balanced
orders.

\section{Discussion}\label{sec:discussion}

\paragraph*{How much the order matters.} The first decision is to leave the
fixed cycle. For values $e^{-x}$ and games of 10 to 15 rounds with $n=3$ to $5$
players, the worst case over the second half of the game lengths is a gap
between the best- and worst-off player of 8 to 13\% of a fair share under the
fixed cycle, 0.5 to 3.0\% under the rotating, snake and Prouhet orders, and 0.5
to 0.9\% under the behind-first rule.
The choice among the balanced orders is then a refinement of order $M^{-2}$, and it matters most where the values have a
well-known ranking and the game is short: when the item values are random, the
fluctuations, of order $M^{-1/2}$ for every fixed order, soon dominate the
systematic differences (Sec.~\ref{sec:draft}).
The same holds in Game~1 when the values are random but bounded: the bias of the
balanced orders falls below the fluctuations after 16 rounds for $n=3$ and 64 for
$n=5$ and 7 (Sec.~\ref{sec:random}). When the values scale with the game, as for exponential or Pareto values, the
bias stays a fixed multiple of the fluctuations, 1 to 6 depending on $n$, and the
choice of order matters at every length (Sec.~\ref{sec:random}).

\paragraph*{Rules of thumb.} The results of Secs.~\ref{sec:theory}
and~\ref{sec:results} translate into a few rules. They hold in the models in which
they were derived, common values and sincere picking unless stated otherwise;
the Limitations below say what these models leave out. Two rules matter more
than the rest. (i) Leave the fixed cycle: its spread decays only as $M^{-1}$, and
it is the worst order in every model we studied, including random values
(Sec.~\ref{sec:random}), a seat advantage (Sec.~\ref{sec:real}) and strategic
play with player-specific valuations (Sec.~\ref{sec:strategic}). (ii) When the
gains are public, let the players who are behind pick first: with common values
the behind-first rule is at least as good as the best of the four fixed orders,
to within 0.2\% in every case of Fig.~\ref{fig:phase}, and far better when the first picks
dominate, as for stretched exponential values or exponential order statistics;
with random values it also corrects the fluctuations (Sec.~\ref{sec:random}). It
was not tested under strategic play. The choice among fixed orders is a
refinement. (iii) When the values have a smooth ranking, use the Prouhet order,
which only needs the base-$n$ digit sum of the round number to know who starts it
(Remark~\ref{rem:practical}), and, if the length of the game can be chosen, make
the number of rounds a multiple of $n$ or of $n^2$. It gains most when the values
flatten out towards the end of the game but not at its start (for values flat at
both ends see (iv)); otherwise, for the model value
curves of Fig.~\ref{fig:phase}, it is within a factor of 2.6 of the better of the
rotating and snake orders. (iv) When the
values are roughly linear, for $n\ge4$, or symmetric about the middle of the
game, use the snake (Fig.~\ref{fig:phase}). (v) With a seat advantage that
changes during the game, use the Prouhet order of round starters with a number
of rounds that is a multiple of $n$ (the seat model of Sec.~\ref{sec:real}).
(vi) With scale-free or heavy-tailed values no round-based order, adaptive or not,
removes the advantage of the first pick (Proposition~\ref{prop:round_bound}); only
an order outside this class or a change of the game itself could. (vii) When the game uses only the beginning of a
long pool, use the snake or the behind-first rule (Sec.~\ref{sec:fixedpool}).
(viii) When the length of the game is fixed and known, an order found by search
for that length is fairer than any standard order, by orders of magnitude for
long games (Sec.~\ref{sec:optimal}), at the price of losing its advantage if the
game stops early.

\paragraph*{Limitations.} We assumed common values and sincere, greedy picking.
With common values this is natural, but with player-specific valuations, known
to all, a player may gain by picking strategically; the subgame-perfect strategy
is found by planning from the end of the game~\cite{kohler1971class,levine2012make}.
Our measure is the spread of shares of additive values. In a shootout the
question is instead whether equally strong teams have equal chances of winning
when the order changes the scoring probabilities, and there no fixed order,
the Thue--Morse order included, is exactly fair~\cite{lambers2021mathematical}; the
two notions of fairness need not rank the orders the same way.
For player-specific valuations known to all, the exact equilibrium of games up to
24 picks changes the spreads by $-11$ to $+36\%$ and keeps the fixed cycle the
worst order, while the noise of the valuations makes the balanced orders nearly
equivalent as it grows (Sec.~\ref{sec:strategic}); longer games, hidden valuations and the
behind-first rule under strategic play remain open.
The end-of-game law of the behind-first rule is proved for two players and for
convex, concave and cosine values; for more players and values singular at the
first pick it rests on computations up to $R=1024$ (Conjecture~\ref{conj:bf}), and
so does the $M^{-1/2}$ decay of its upper mode for random exponential values
when $n\ge3$ (Proposition~\ref{prop:lead_kept} proves it for $n=2$).
We used the consumed convention, in which a game of any length shares the whole
pool. When a long pool is stopped early (Sec.~\ref{sec:fixedpool}) the game sees
only the linear start of the profile, and the snake and the behind-first rule
are then the best orders. The value profiles and the seat
model are idealizations, and no real data enter the analysis, except for one
kind of draft value curve, measured in eleven seasons (Sec.~\ref{sec:fixedpool}),
on which the classification predicts the outcome: the fixed cycle worst, the
balanced orders usually within a factor of 1.5 of one another, and the
behind-first rule better by a large factor, except in a season with one
outstanding player; real drafts add roster needs, private rankings and noisy
picking, which we left out.

\paragraph*{Outlook.} Three extensions would test the results outside the
idealized models: seat advantages fitted to records of real multiplayer games,
controlled play of a drafting game under the different orders, and artificial
agents playing such a game. The last two need many games, since the differences
between the balanced orders are of the order of a percent. On the theory side,
the behind-first rule for profiles that are neither convex nor concave, the cosine
aside, and the optimal adaptive rule remain open. The multipole picture of
Sec.~\ref{sec:physics} suggests orders with a chosen multipole order as a tunable
compromise between simplicity and fairness.

\section{Conclusion}\label{sec:conclusion}
Prouhet's partition of 1851, which gives pick $k$ to player $\dsum(k)\bmod n$, is
the natural generalization of the Thue--Morse order to $n$ players, and its
algebraic properties are well
known~\cite{prouhet1851memoire,wright1959prouhet,bolker2016prouhet}. Work on
picking sequences compares their guarantees for given
valuations~\cite{celine2026comparing}, and for more than two players the
advantage of balanced orders had been found to be mixed~\cite{dolgopolov2016equitable}.
What was missing is how much the order helps in a game that may stop at any
time. We have given a scaling answer. For fixed orders the unfairness separates
into a bulk part, set by the trend of the values over the whole game, and a
boundary part, set by its last rounds. The Prouhet order removes the bulk at
every order in $1/M$, so its worst case over stopping times is
$\Spread^\ast\sim M^{-(\ell^\ast+1)}$, fixed by how flat the values are at the end of
the game and by the base-$n$ digits of $M$, while the rotating and snake orders
keep a bulk term $M^{-2}$ and the fixed cycle $M^{-1}$. This explains both the
cases in which the Prouhet order wins by large factors and why, in a typical
game, it is within a small factor (at most 2.6 for the model value curves of
Fig.~\ref{fig:phase}) of the rotating and snake orders; for values flat at both ends the snake wins. In the
language of aperiodic order the cancellation is that of a multipole of infinite
order, a generating-function structure it shares with multipolar driving of
quantum many-body systems~\cite{zhao2021random}.

Where the first picks dominate, the balanced orders share the exponent set by the
singularity and differ only by a constant, and the question becomes whether an
order tuned to the values can do better. The behind-first rule, carried over from
penalty shootouts~\cite{anbarci2021designing}, does so without knowing the values in
advance: it forgets the start of the game and reaches
the end-of-game law (proved for two players and for convex or concave values,
conjectured in general), which makes it better than the fixed orders we studied
whenever the values scale with the game; for scale-free and heavy-tailed values a
bound set by the first round holds for every round-based rule, adaptive or not.
In per-round drafts only the counts of positions matter, so the Prouhet order is
no better than the rotating one, and the behind-first rule again does better than
both. For a seat advantage the boundary law holds at the level of rounds, and the
Prouhet order wins by a full power of their number when it is a multiple of $n$ or
the advantage fades by the end.
With random values the systematic spread follows the same laws, and its ratio
to the fluctuations of the values decides whether the order matters: for bounded
values the bias of the balanced orders is lost in the noise after 16 to 64 rounds
for three to seven players (512 for ten), while for values that scale with the
game it stays a fixed multiple of
the fluctuations, so that the order matters at every length, and the behind-first
rule corrects the fluctuations as well.
An exhaustive search over round-based orders, in games of up to 7 to 24 rounds,
shows that, for an unknown game
length, the Prouhet order is optimal or nearly so for two players and within a
factor of 1.5 to 28 of the optimum for three to five, with the behind-first rule
closer still; the largest factors are for values that flatten at the end, and whether
they stay bounded in longer games is open. For a known length a tailored order is fairer by
orders of magnitude.
Strategic play with player-specific valuations leaves the fixed cycle the worst
order, while as the valuations become more personal their noise, rather than
the order, sets the spread of the balanced orders.

The practical advice is short, and holds in the models studied here (common
values and sincere picking, unless stated otherwise; see the Limitations in
Sec.~\ref{sec:discussion}). Most of the gain comes from two steps: leave the
fixed cycle, and, when the gains are public, let the players who are behind pick
first. Among fixed orders, use the Prouhet order when the values have a smooth,
known ranking, with a number of rounds that is a multiple of $n$ or $n^2$ if the
length of the game can be chosen; it wins by large factors when the values
flatten at the end or the number of rounds is such a multiple, and is within a
factor of 2.6 of the rotating and snake orders otherwise, for the model value curves
tested; irregular measured curves can exceed it (Sec.~\ref{sec:fixedpool}). Use the snake instead
for linear values with four or more players, for values symmetric about the
middle of the game, and when only the start of a long pool is used.

\paragraph*{Data and code availability.}
All results can be reproduced with the code and data archived in
Ref.~\cite{diaz2026fair}.

\begin{acknowledgments}
I am grateful to Gustavo Tontini for the many fruitful discussions we have shared
over the years, among them the ones that brought this work to life, and for reading
and thoroughly reviewing the manuscript. This research received no funding. It was
carried out by the author on his own time, and all computations were run on a
personal computer.
During the preparation of this work the author used Claude (Anthropic) to draft the
text, to derive and check proofs, to write and check the code of the simulations,
analysis and plotting, and to search for and check references. The author reviewed
and edited the content as needed and takes full responsibility for the content of the
publication.
\end{acknowledgments}

\end{document}